\documentclass[journal]{IEEEtran}

\usepackage{algorithm}
\usepackage{algpseudocode}
\usepackage{makecell}
\usepackage{amsmath}
\usepackage{amssymb}
\usepackage[hidelinks]{hyperref}

\ifCLASSINFOpdf
   \usepackage{graphicx}
\else
\fi

\begin{document}
\title{Post-hoc, Source-agnostic Image Watermarking Robust Against Next-frame Prediction Attack}

\author{Tin Thein Thwel, Fok Kar Wai, Vrizlynn L. L. Thing ~\IEEEmembership{}
    ~\IEEEmembership{}
        ~\IEEEmembership{}%
\thanks{This work has been submitted to the IEEE for possible publication. Copyright may be transferred without notice, after which this version may no longer be accessible.
}}

\markboth{Preprint}%
{Post-hoc, Source-agnostic Image Watermarking Robust Against Next-frame Prediction Attack}

\maketitle

\begin{abstract}
With the prominence of AI, existing image watermarking techniques fail
to defend against removal attacks powered by deep generative models,
which undermines proof of content ownership. The recent Next Frame
Prediction Attack (NFPA) defeats state-of-the-art imperceptible
watermarking schemes previously considered robust. NFPA regenerates
the image through an adversarial latent warp, which removes the
watermark while preserving visual quality. To defend against NFPA
attack, we propose a post-hoc, source-agnostic, multi-bit
watermarking system. Our proposed system uses a frozen latent diffusion model as a
defender-controlled codec: the input image is inverted to its
noise-state latent, and an error-correction-coded payload is written
into the Fourier magnitude of one latent channel, leaving the phase
spectrum untouched. Spatial translation leaves the magnitude spectrum
invariant, so the adversarial warp cannot displace the payload. At
extraction, a null-calibrated zero-bit gate precedes payload decoding
at a 1\% false-positive rate. We evaluate on six image sources: four
generative models (Stable Diffusion 2.1, SDXL, Flux.1, PixArt) and two
real-image datasets (MS-COCO, FFHQ). After NFPA, the proposed system achieves a
true positive rate of 0.900 to 0.997 at a 1\% false positive rate
across the six image sources, while ZoDiac reaches 0.014 to 0.088 and
VINE-R 0.002 to 0.038 under the same attack. The embedded 16-bit
payload is recovered exactly on 0.860 to 0.992 of the images across
the six sources. The proposed system also withstands standard distortions, from
JPEG compression and noise to rotation and cropping.
\end{abstract}


\IEEEpeerreviewmaketitle

\section{Introduction}
\IEEEPARstart{G}{enerative} models now produce synthetic images indistinguishable from photographs, therefore platforms face a central provenance problem: telling synthetic images from real ones, attributing generated content to its producer, and binding a small identifier to an image that survives redistribution. 
Imperceptible watermarking is
the natural tool for these tasks, yet the same generative models have
broken its main assumption. Older removal attacks had to distort the
image, so robustness meant surviving distortion; a generative model
instead rebuilds the image, keeping the content while dropping the mark, and for one whole attack class this removal is provable~\cite{zhao2024provably}.

The diffusion era has produced strong generation-time watermarking solutions that embed the watermark during sampling: Tree-Ring~\cite{wen2023treering}, Gaussian Shading~\cite{yang2024gaussianshading},
RingID~\cite{ci2024ringid}, and Stable
Signature~\cite{fernandez2023stablesignature}. A generation-time mark requires control of
the generation step, so it cannot mark images from other models, real
photographs, or images already in circulation. Post-hoc methods remove
that limit, including the learned encoder-decoder systems from
HiDDeN~\cite{zhu2018hidden} through RoSteALS~\cite{bui2023rosteals} to
VINE~\cite{lu2025vine}, and the latent-frequency methods such as
ZoDiac~\cite{zhang2024zodiac}. The post-hoc setting is also the deployed
one: SynthID-Image watermarks post-hoc and model-independently at a
scale of more than ten billion images and video
frames~\cite{gowal2025synthid},with its behavior under adversarial regeneration unreported.

The central threat considered in this work is the regeneration attack~\cite{zhao2024provably,liu2025ctrlregen}, whose strongest measured variant is the next-frame prediction attack (NFPA) of Qiu et al.~\cite{qiu2025nfpa}. NFPA inverts the watermarked image into a latent, applies an adversarial translation warp, and regenerates a perceptually equivalent image through cross-frame attention. In its original evaluation, NFPA defeated all eight imperceptible watermarking schemes its authors tested~\cite{qiu2025nfpa}, and the same attack removes ZoDiac~\cite{zhang2024zodiac} and VINE-R~\cite{lu2025vine} almost completely in the baseline comparison of Section~\ref{sec:evaluation}. Therefore, this work focuses on surviving NFPA. At the same time, robustness against existing attacks and manipulations remains equally important, because an image is routinely compressed, resized, and cropped during ordinary redistribution. For this reason, this work also evaluates the proposed system under standard valumetric attacks, geometric transforms, other regeneration attacks, and forgery attempts.

We present a post-hoc, source-agnostic, multi-bit
image watermarking system that is robust against NFPA. The proposed system treats a
frozen latent diffusion model~\cite{rombach2022ldm} as a shared codec through which any image can be inverted, marked, and re-inverted for reading. The embedder inverts the original image into the latent
space~\cite{song2021ddim} and writes an error-correction-coded payload
into the Fourier magnitude of one latent channel, on a grid of cells
folded so that conjugate frequency pairs always carry the same bit; the
phase spectrum is left untouched. A self-read after embedding confirms
that the mark is present at a target strength before the image is
released. On the reading side, a zero-bit presence gate, calibrated on
held-out unmarked images to a fixed false-positive rate, must pass
before any payload is decoded.

The defense follows from the structure of this carrier rather than from
adversarial training; the only trained component is the payload reader,
which is trained once and then frozen. A spatial translation leaves the
magnitude spectrum unchanged, so the warp at the core of NFPA cannot
displace the payload. 

The contributions of this work are:
\begin{enumerate}
\item A frozen-codec watermarking architecture that marks any image. The
carrier is the warp-invariant Fourier magnitude of one latent channel, partitioned into
Hermitian-folded cells. 
\item A composition lock and residual-transplant output path that delivers the watermark on
the original pixels instead of a regenerated image, avoiding the
fidelity floor of a full codec round-trip.
\item A self-checking, training-free embedder, which reads its own
output and moves to the next write depth in a fixed schedule when the
clean self-read falls below a target. 
\item A fail-safe, gate-first decoder, in which a zero-bit presence gate, calibrated
on a held-out null set to a 1\% false-positive rate and frozen before
evaluation, must pass before the decoder releases any payload. 
\end{enumerate}

Taken together, these four components provide, to the best of our
knowledge, the first post-hoc multi-bit watermark shown to be robust against the
next-frame prediction attack with exact payload recovery. The remainder
of this work is organized as follows. Section~\ref{sec:related} reviews
related work, and Section~\ref{sec:threat} states the problem
formulation and threat model. Section~\ref{sec:method} describes the
proposed system. Section~\ref{sec:evaluation} presents the evaluation,
including the baseline comparison, and Section~\ref{sec:analysis} gives
the analysis and discussion. Section~\ref{sec:limitations} states the limitations and
future work, and Section~\ref{sec:conclusion} concludes this
work.

\section{Related Work}
\label{sec:related}
Image watermarking can be classified into visible and imperceptible
methods. Work on proving ownership centers on the imperceptible method,
where the watermark is hidden from human perception. Imperceptible methods
can be classified by deployment time. Generation-time methods watermark the image while it is being generated. Post-hoc methods mark an existing image after the
fact; they can be classified into two families according to their
technique: learned encoder-decoder methods and latent-frequency
methods. The proposed system is a post-hoc, latent-frequency method; the existing literature also calls these in-processing and post-processing.
\subsection{Generation-Time Semantic Watermarks}
Generation-time methods embed the mark during sampling: Tree-Ring
writes a concentric pattern into the Fourier domain of the initial
latent~\cite{wen2023treering}, Stable Signature fine-tunes the VAE
decoder~\cite{fernandez2023stablesignature}, DiffMark injects a learned
perturbation at every denoising step~\cite{nguyenle2026transferable}
(distinct from the deepfake framework of the same
name~\cite{sun2026diffmark}), and recent members add forgery-resistant
key search~\cite{arabi2025hidden}, dual-domain
marks~\cite{li2025gaussmarker}, and guidance-based
writing~\cite{gesny2026guidance}. The NFPA reference evaluation
reports this family collapsing under regeneration, with Stable
Signature and Gaussian Shading at 0.00 and an average of 0.04 across
the eight evaluated schemes~\cite{qiu2025nfpa}. All of them require
control of the generation step, so they are neither post-hoc nor
source-agnostic.

\subsection{Post-Hoc Watermarks: Learned Encoder-Decoder Family}
The learned family trains an encoder-decoder pair end to end, so its
robustness is bound to the distortions simulated in training; it
extends from HiDDeN~\cite{zhu2018hidden} through
RoSteALS~\cite{bui2023rosteals}, adversarially trained
ensembles~\cite{huang2025ensemble}, face-scoped
RecoverMark~\cite{an2026recovermark}, deployed
SynthID-Image~\cite{gowal2025synthid}, and localized Watermark
Anything~\cite{sander2025wam}, none of which reports behavior under a
regeneration-class attack. VINE~\cite{lu2025vine} is the strongest
recent member and the baseline measured in this work: VINE-R carries
100 bits with an SDXL-Turbo encoder and a ConvNeXt-B decoder,
trains for robustness against editing and
regeneration-style transformations, accepts arbitrary images, and
ships no error correction and no presence gate.

\subsection{Post-Hoc Watermarks: Latent-Frequency Family}
ZoDiac~\cite{zhang2024zodiac}, the second baseline measured in this
work, optimizes a per-image perturbation of the initial latent of a
frozen diffusion model at embedding time and detects a zero-bit mark.
FreqMark~\cite{guo2024freqmark} optimizes a per-image Fourier
perturbation and reads 48 bits from feature comparisons, and
PhaseMark~\cite{lee2026phasemark}, concurrent with this work, writes
into the phase of mid-band latent frequencies without per-image
optimization; neither is evaluated under an adversarial warp, and
PhaseMark's own ablation confirms that ignoring conjugate symmetry
loses detection reliability. Our proposed system writes into the warp-invariant
magnitude and recovers an exact payload.

\subsection{Positioning}
Table~\ref{tab:positioning} compresses the review along the five
properties that the threat model of this work demands: a post-hoc write, a multi-bit payload, a training-free writer, without per-image
optimization, and
measurement under NFPA, which is the
robustness question of this work. No existing framework holds all five properties, and the
constraints listed in the rows are the gaps that the design of
Section~\ref{sec:method} closes; the constraint listed for the proposed system, a
codec fidelity cost, is the trade-off accepted to close them.

There are some frameworks in Table~\ref{tab:positioning} that carry a larger payload than our proposed system. The comparison in this work, however, concerns the payload that survives NFPA rather than the payload written. Stable Signature falls to a detection rate of 0.00 under NFPA~\cite{qiu2025nfpa}, and the remaining multi-bit frameworks have not been reported under NFPA. Section~\ref{sec:baseline-nfpa} compares our proposed system with the post-hoc baselines under a common protocol using the attack authors' official implementation, on detection rate at a 1\% false-positive rate, and reports exact payload recovery for the proposed system on the same attacked reads. The larger capacities also depend on either control of the generation step or a trained writer, neither of which this work requires.

\begin{table*}[!ht]
\caption{Structural comparison of the frameworks reviewed in this section. }
\label{tab:positioning}
\centering
\setlength{\tabcolsep}{5pt}
\begin{tabular}{l l l l l l p{3.2cm}}
\hline
Framework & Post-hoc & Multi-bit & \makecell[l]{Training-free\\embedder} &
\makecell[l]{Optimization-free\\embedder} & \makecell[l]{Measured under\\NFPA} & Limitation \\
\hline
Tree-Ring~\cite{wen2023treering} & No & No (zero-bit) & Yes & Yes &
measured in NFPA~\cite{qiu2025nfpa} &
generation-time only \\
Stable Signature~\cite{fernandez2023stablesignature} & No & Yes (48-bit) & No & Yes &
measured in NFPA~\cite{qiu2025nfpa} &
decoder fine-tuning \\
DiffMark~\cite{nguyenle2026transferable} & No & Yes (30-/128-bit) & No & Yes &
not measured & sampling-time only \\
HiDDeN~\cite{zhu2018hidden} & Yes & Yes (30-bit) & No & Yes &
not measured &
superseded by VINE-R \\
RoSteALS~\cite{bui2023rosteals} & Yes & Yes (100-bit) & No & Yes &
not measured &
superseded by VINE-R \\
RecoverMark~\cite{an2026recovermark} & Yes & No (zero-bit) & No & Yes &
not measured & face domain only \\
VINE-R~\cite{lu2025vine} & Yes & Yes (100-bit) & No & Yes &
Yes (Sec.~\ref{sec:baseline-nfpa}) & no error correction \\
ZoDiac~\cite{zhang2024zodiac} & Yes & No (zero-bit) & Yes & No &
Yes (Sec.~\ref{sec:baseline-nfpa}) & per-image optimization\\
Ours  & Yes & Yes (16-/32-bit) & Yes & Yes &
Yes (Sec.~\ref{sec:evaluation}) & codec fidelity cost \\
\hline
\end{tabular}
\end{table*}

\section{Problem Formulation and Threat Model}
\label{sec:threat}

\subsection{Roles and Assumptions}

The threat model consists of a defender and an adversary. The defender
embeds, detects, and extracts watermark data using private decision
thresholds. The adversary's objective is to make the embedded watermark undetectable or its payload unrecoverable while preserving the perceptual quality of the image. The adversary has access to the watermarked image, unrestricted computational resources, and full knowledge of the method class, but not the defender's frozen artifacts. It applies a transformation to the marked image before the image is processed by the defender's detector and decoder.

\subsection{Detection, Extraction, and Adversarial Objectives}
Detection and extraction answer different questions: the former asks whether a watermark is present, and the latter asks what exact payload the image carries. The two are not interchangeable. A detector can fire while the payload is unrecoverable, and, more dangerously, a payload decoder can accept an incorrect payload. The architecture therefore separates a scalar ring statistic with a
calibrated threshold from the payload decoder, and orders them strictly.

Formally, the defender owns an embedder $E$ and a decoder $D$. The
embedder maps an original image $x$ and a $k$-bit payload
$p \in \{0,1\}^{k}$ to a marked image $x_b = E(x, p)$. The decoder maps
any image $y$ to either an absence report $\bot$ or a payload,
\begin{equation}
\label{eq:decoder}
D(y) \in \{\bot\} \cup \{0,1\}^{k}, \;
\Pr\!\left[\, D(y) \neq \bot \,\right] \le \alpha
\; \text{for unmarked } y,
\end{equation}
where $\alpha$ is the false-positive rate, fixed at $0.01$ throughout
this work. The adversary applies a transform $A$ from the measured
attack classes to the marked image. The defender's objective is exact
recovery through the attack channel: maximize
$\Pr\!\left[\, D(A(E(x,p))) = p \,\right]$ subject
to~\eqref{eq:decoder} and a fidelity limit.

The two adversary goals, making the watermark undetectable and making the payload unrecoverable, map directly onto this statement. Removal
chooses $A$ so that $D$ reports $\bot$ or a wrong payload at an
acceptable fidelity cost to the attacker, and forgery causes $D$ to
accept an image the defender never marked, which
violates~\eqref{eq:decoder}.

\subsection{The Primary Attack: Next-Frame Prediction Attack}

The primary attack of this work is the next-frame prediction
attack~\cite{qiu2025nfpa}. NFPA treats the watermarked image as one
frame of a video and synthesizes the next frame: it inverts the image
into a latent, applies an adversarial translation warp to that latent,
and regenerates a perceptually equivalent image through cross-frame
attention. The warp displaces any spatially anchored pattern, and the
regeneration resamples the fine structure that pixel-domain marks live
in, which is why NFPA removes eight previously robust schemes in
the measurements of its authors~\cite{qiu2025nfpa}. NFPA preserves
what it must preserve to keep the image useful: the content, and with it
the coarse structure of the latent. This preserved structure is the
surface on which the defense of Section~\ref{sec:method} is built. Zhao
et al.~\cite{zhao2024provably} established the formal removal guarantee
for the broader regeneration class to which NFPA belongs.

\subsection{Other Removal Attacks}

Beyond the primary attack, three further removal classes are measured. Valumetric processing covers compression, resizing, blur, noise, brightness, and contrast. Geometric transforms cover flip, rotation, and crop. Other regeneration configurations cover VAE regeneration, diffusion regeneration, the deterministic inversion round-trip, and full resynthesis~\cite{liu2025ctrlregen}. These three classes reflect the removal strategies reported at security venues, which include a universal attack on defensive watermarking~\cite{kassis2025unmarker} and a removal of Tree-Ring using public knowledge only~\cite{lin2025crack}. The winning pipeline of a public removal challenge notes that spatial translation alone disrupts Tree-Ring~\cite{shamshad2025firstplace}, which independently supports the choice of a translation-invariant carrier.

\subsection{Forgery Attacks}

The forgery direction covers random images, search-assisted false accepts, attacker-chosen payloads, and copy attacks~\cite{kutter2000copy, cox2008watermarking}.
All attacks described in this section are measured in Sections~\ref{sec:evaluation} and~\ref{sec:analysis}.

\section{Proposed Method}
\label{sec:method}

\subsection{Overview}
\begin{figure*}[!t]
\centering
\includegraphics[width=0.92\textwidth]{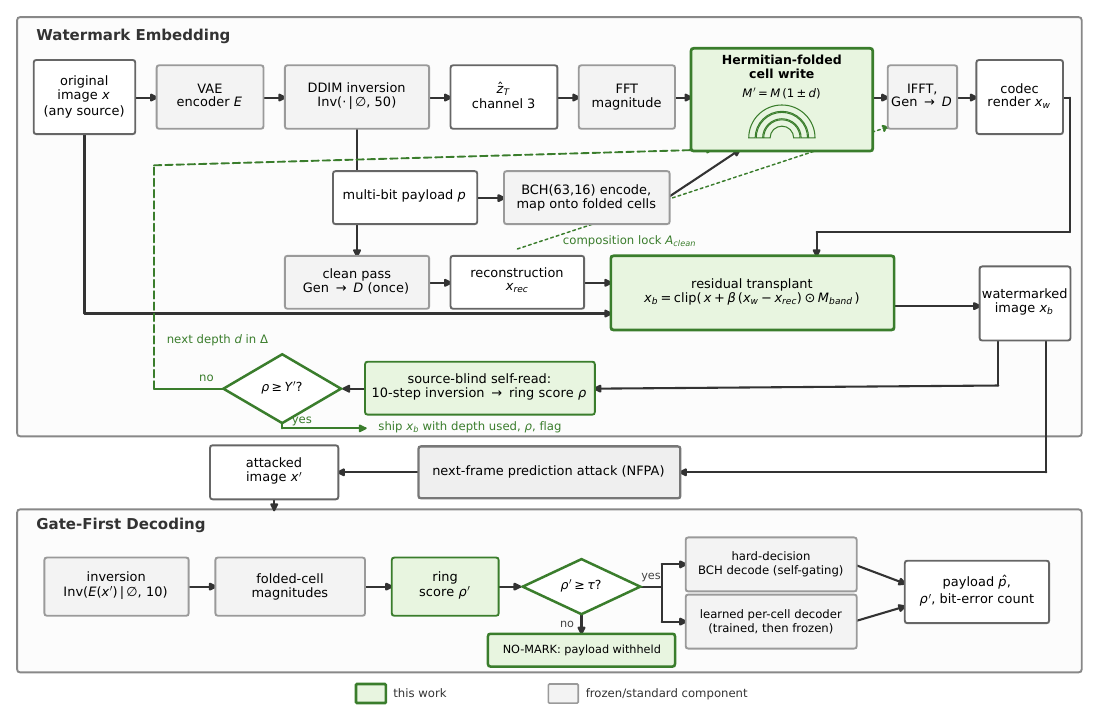}
\caption{Architecture of the proposed system. The green components represent
the contributions of this work. The other measured attack classes of
Section~\ref{sec:evaluation} enter at the same position as NFPA.}
\label{fig:architecture}
\end{figure*}

The proposed system has two components, an embedder and a decoder, as shown in Fig.~\ref{fig:architecture}. The embedder inverts the original input image through the frozen codec into an initial latent, takes channel three of that latent into the Fourier magnitude domain, partitions a ring of Hermitian-folded cells, writes the BCH-coded watermark payload across them, and delivers the written signal back onto the original pixels. The main contributions of this work in this component are the following. The warp-invariant folded magnitude carrier is its write mechanism: the payload scales the Fourier magnitude over the folded cells, because a spatial warp leaves the magnitude unchanged. The composition lock and residual transplant are its delivery mechanism: they move the watermark onto the original pixels without rewriting image content, which keeps the method post-hoc. The embedder also checks its own write with a source-blind self-read and writes deeper when the watermark is weak; one payload-free clean pass, run once per image, supplies both inputs of the delivery mechanism, the reference reconstruction for the transplant and the cached attention for the composition lock. Between embedding and decoding, NFPA is treated as an external attack on the delivered image. The decoder then establishes presence and recovers the payload from the re-inverted latent. Its main contribution is the gate-first read path: a presence gate runs before the two-path payload decode, so no payload is released without an established mark. The six-source evaluation under a single frozen pipeline is presented in Section~\ref{sec:evaluation}.

A latent diffusion model~\cite{rombach2022ldm} pairs a VAE
encoder-decoder with a denoising network. DDIM
sampling~\cite{song2021ddim} is deterministic, so it admits an
approximate inverse: given an image, encoding and reverse-DDIM produce a
latent whose forward pass reproduces the image up to inversion error.
The proposed system uses one frozen model in this codec role. Determinism matters
twice: the embedder and the reader must land in the same latent, and the
null distribution of the detection statistic must be stable enough to
calibrate a threshold.

\subsection{Fourier-Magnitude Carrier with Hermitian-Safe Folding}
\label{sec:carrier}
The carrier decides where the payload lives, and it must survive the spatial warp and fine-detail resampling that NFPA applies. It occupies an annulus of the shifted 2-D spectrum of one
latent channel, partitioned into 22 radial bands and 6 angular sectors
with the angle taken modulo $\pi$, giving 132 cells. The real-valued
latent forces Hermitian symmetry on its spectrum: antipodal bins are
conjugate twins. Folding the angle guarantees that a
bin and its twin always share one cell and one bit.
Section~\ref{sec:verification} states this as a proposition and confirms
it empirically.

Formally, let $z$ denote latent channel 3 and $F=\mathrm{FFT2}(z)$ its
centered spectrum, with magnitude $M(u)=|F(u)|$ and phase $\varphi(u)$
at frequency bin $u=(u_x, u_y)$. Each bin has radius $r(u)=\|u\|$
and folded angle $\theta(u)=\operatorname{atan2}(u_y, u_x) \bmod \pi$.
The cell map assigns every carrier bin to one of 132 cells,
\begin{equation}
\label{eq:cellmap}
c(u)=\bigl(b(r(u)),\, s(\theta(u))\bigr),\quad r(u) \in [12, 28),
\end{equation}
with 22 radial bands $b(\cdot)$ and 6 angular sectors $s(\cdot)$.
Because $z$ is real-valued, the spectrum obeys Hermitian symmetry,
$F(-u)=F(u)^{*}$, so antipodal bins are conjugate twins. The folded
angle gives $c(-u)=c(u)$: a bin and its twin always land in the same
cell and carry the same bit. The write then scales magnitude only,
leaving phase untouched:
\begin{equation}
\label{eq:write}
\begin{aligned}
M'(u) &= M(u)\,\bigl(1 + d\,\sigma_{c(u)}\bigr),\quad
F'(u)=M'(u)\, e^{i\varphi(u)},\\
z' &= \operatorname{Re}\bigl(\mathrm{IFFT2}(F')\bigr),
\end{aligned}
\end{equation}
where $d$ is the write depth of the depth schedule,
$\sigma_c \in \{+1, -1\}$ is the coded bit carried by cell $c$ ($+1$ for
bit one and $-1$ for bit zero), and the primed symbols $M'$, $F'$, and
$z'$ are the written magnitude, the written spectrum, and the written
latent channel. Without the fold, a conjugate pair carrying opposite
bits receives gains $1+d$ and $1-d$, and the real projection
in~\eqref{eq:write} averages them back to 1, which is the margin
collapse described above.

Symmetric embedding in the DFT magnitude of real images is classic
practice: Solachidis and Pitas embedded a circularly symmetric,
sector-partitioned ring in the pixel-domain DFT for exactly this
reason~\cite{solachidis2001circular}. The folded-sector cell map carries
that classic requirement into the latent multi-bit setting, where each
cell holds an independent payload bit and the fold is what keeps every
conjugate pair on one bit.

The design rationale is translation invariance: a spatial shift of the
latent multiplies the spectrum by a linear phase ramp and leaves the
magnitude unchanged. The adversarial warp inside NFPA acts, to first
order, as a translation of the latent, so the warp alone cannot
remove a magnitude-domain mark. The residual threat is the fresh
generation, the resampling, and the coarse re-inversion that come with
it.

The write rule in~\eqref{eq:write} is classical: it is the
multiplicative spread-spectrum embedding of Cox et
al.~\cite{cox1997spread}, applied per cell to the latent spectrum.
Equations~\eqref{eq:cellmap} and~\eqref{eq:write} formulate the proposed
construction by integrating these three components into a robust
Hermitian-folded-cell write operator,
\begin{equation}
\label{eq:writeop}
\begin{aligned}
W_{d,p}(z) &= \operatorname{Re}\bigl(\mathrm{IFFT2}(G \odot
\mathrm{FFT2}(z))\bigr),\\
G(u) &= 1 + d\,\sigma_{c(u)},\quad c(u)=c(-u),
\end{aligned}
\end{equation}
where $z$ is latent channel 3 of the inverted latent; $\mathrm{FFT2}$
and $\mathrm{IFFT2}$ are the centered two-dimensional Fourier transform
and its inverse; $\operatorname{Re}(\cdot)$ is the real part; and
$\odot$ is the element-wise product. $G$ is the gain field:
$G(u)=1 + d\,\sigma_{c(u)}$ on the carrier bins of the annulus
$r \in [12, 28)$, and $G(u)=1$ everywhere else, so bins outside the
carrier stay untouched. The subscripts $d$ and $p$ are the two inputs of
the operator. The write depth $d$ is chosen by the depth schedule
$\Delta$ of Algorithm~\ref{alg:embed}. The payload $p$ enters through
$\sigma_c$, taken from the BCH codeword of $p$ mapped onto the cells.
The constraint $c(u)=c(-u)$ is the fold of~\eqref{eq:cellmap}: a bin
and its conjugate twin always receive the same gain, which keeps
$W_{d,p}$ real-consistent.

\subsection{Composition Lock and Residual Transplant}

This stage carries the written spectrum from the latent into the delivered pixels while keeping the image content unchanged.
The embedder applies the write operator~\eqref{eq:writeop} at the
scheduled depth $d$. The forward sampler regenerates the image under a
composition lock of weight $w$: the payload-free clean pass caches its
self-attention keys and values, and the marked pass injects them at
every sampling step, therefore the layout of the regeneration follows the
original image while the written spectrum stays in the latent.

Delivering the locked resynthesis directly would still rewrite image content,
 which is unacceptable for real photographs. The proposed system instead computes two codec outputs per image: the no-payload round-trip (the repaint baseline) and the watermarked resynthesis. The delivered image adds the amplified difference of the
two, masked to the pixel band where the repaint error is largest, onto
the original image. Appendix~A shows where the delivered energy concentrates; image content outside the band never changes.

\subsection{Embedder: Self-Read Depth Control}

Codec fidelity works against watermark strength: the more faithfully the
codec reconstructs an image, the smaller the repaint difference and the
weaker the written energy. Generated images reconstruct well and
therefore embed weakly. The embedder compensates by reading its own
output: when the clean self-read ring score falls below a target floor,
the write depth rises to the next level of the fixed schedule, and the
latent is written again at that depth. The inversion and the repaint
baseline are computed once and shared across all depth levels. Outputs
below a hard floor carry an embedding-failure flag; outputs between the
two floors carry a below-target flag. Flagged items stay in every
reported denominator.

\begin{algorithm}[t]
\caption{Post-Hoc Embedding with Self-Read Depth Control}
\label{alg:embed}
\begin{algorithmic}[1]
\Require original image $x$ ; payload $p$; frozen
  codec $(\mathcal{E},\mathcal{D},\mathrm{Inv},\mathrm{Gen})$;
  frozen operating point: cell map $\mathcal{C}$,
  composition-lock weight $w$, transplant gain $\beta$, depth
  schedule $\Delta$, self-read target $Y'$, hard floor $Y$
\Ensure watermarked image $x_b$; status flag
\State $z_0 \gets \mathcal{E}(x)$
\State $\hat{z}_T \gets \mathrm{Inv}(z_0 \mid \varnothing,\,50)$
  \Comment{DDIM, empty prompt}
\State $x_{\mathrm{rec}} \gets
  \mathcal{D}(\mathrm{Gen}(\hat{z}_T))$;
  cache attention $A_{\mathrm{clean}}$
\State encode $p$ into the BCH(63,16) codeword(s); map onto $\mathcal{C}$
\For{each depth $d \in \Delta$, in increasing order}
  \State write: each carrier bin $\times\,(1 \pm d)$ by its
    bit; phase kept
  \State $x_w \gets \mathcal{D}(\mathrm{Gen}(
    \hat{z}_T^{\mathrm{wm}}))$, injecting $A_{\mathrm{clean}}$
    at weight $w$
  \State $x_b \gets \mathrm{clip}\!\big(x + \beta\,
    (x_w - x_{\mathrm{rec}}) \odot M_{\mathrm{band}}\big)$
  \State $\rho \gets$ ring score of $\mathrm{Inv}(x_b,\,10)$
    \Comment{self-read}
  \If{$\rho \ge Y'$} \textbf{break} \EndIf
\EndFor
\State \textbf{flag:} $\rho < Y$: embedding failure;
  $Y \le \rho < Y'$: below target
\State \Return $x_b$, depth used, $\rho$, flag
\end{algorithmic}
\end{algorithm}

\subsection{Decoder: Gate First, Then Decode}
\label{sec:decoder}
Reading is strictly ordered, gate first and then decode, so that no
payload is released before the presence of a mark has been established.
The zero-bit ring statistic aggregates written-band magnitude radially
and compares the result to a threshold calibrated on a held-out null set
at 1\% false-positive rate and frozen before evaluation. The aggregation
is angle-blind, which makes the statistic rotation-invariant by
construction. Only on a gate pass does the decoder run, and it runs
along two paths. The hard-decision path thresholds each selected cell
against the global median and hard-decodes the BCH(63,16) codeword or
codewords of the active configuration; a random 63-bit cell reading passes one
decode with probability about 0.5\%, so the path checks its own output.
The decoder-assisted path replaces the thresholded readings with
per-cell scores from the learned decoder before the same decode; this
path is not self-checking and relies on the gate. On a gate fail, the
decoder reports absence and withholds any payload. 

\begin{algorithm}[t]
\caption{Gate-First Decoding}
\label{alg:decode}
\begin{algorithmic}[1]
\Require candidate image $x'$; frozen codec and cell map of Algorithm~\ref{alg:embed}; frozen codeword selection $S$;
  gate threshold $\tau$ (1\% FPR, frozen before evaluation)
\Ensure payload $\hat{p}$ with a decode report, or
  \textsc{no-mark}
\State $\hat{z}'_T \gets \mathrm{Inv}(\mathcal{E}(x')
  \mid \varnothing,\,10)$
\State read the folded-cell magnitudes of the carrier channel
\State $\rho' \gets$ ring score
\If{$\rho' < \tau$}
  \State \Return \textsc{no-mark} \Comment{payload withheld}
\EndIf
\State \emph{hard-decision path}: threshold cells of $S$ against the
  global median; hard-decode BCH(63,16) \Comment{self-gating}
\State \emph{decoder-assisted path}: per-cell scores from the learned
  decoder; decode per the frozen rule \Comment{not self-gating}
\State \Return $\hat{p}$, $\rho'$, bit-error count, path
\end{algorithmic}
\end{algorithm}

Under geometric transforms, a synchronization-assisted read precedes
Algorithm~\ref{alg:decode} and selects the best-ring candidate; the
identical gated read then runs unchanged. The standard-attack results
describe this read together with its measurements. Sync-assisted results
are a distinct statistic and carry that label wherever they are
reported; the search multiplicity is charged to the forgery analysis, as described in Section~\ref{sec:multiplicity}.

\subsection{ECC-BCH Error-Correcting Mechanism}

One binary code, BCH(63,16), protects the payload in both
configurations. It corrects up to 11 errors; the probability that a
random 63-bit word decodes to a valid codeword is about 0.5\%, so the
code also serves as a check on its own output. The 16-bit configuration
carries one codeword on the frozen 63-cell selection. The 32-bit
configuration carries two codewords of the same code on the extended
carrier band, and accepts a read only when both codewords decode.

\begin{figure}[!ht]
\centering
\includegraphics[width=0.85\linewidth]{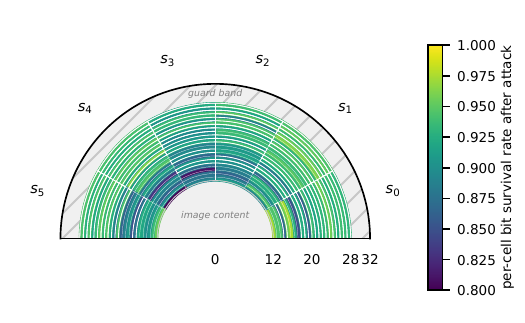}
\caption{Per-cell bit survival rate under NFPA on the 16-bit grid
$r \in [12, 28)$, SD 2.1 source, $n=1000$; the white outline marks the
63 codeword cells.}
\label{fig:cellsurvival}
\end{figure}

\textit{Payload width and the code family.} The payload width was chosen after measuring the channel, rather than fixed in advance. The first design
carried 32 bits alone, on BCH(63,36) with $t=5$. Measurement showed
that this option cannot give a guarantee: after NFPA, on the design-time ranking split, the selected 63 cells show a bit-error rate of 0.059, so an average word carries about 3.7 errors, that is, inside $t=5$ on average; the measured
error-weight distribution, however, runs from a median of 3 up to a
maximum of 19, and $t=5$ leaves no margin against that spread. The $n=1000$ measurement of Fig.~\ref{fig:cellsurvival} gives a higher rate of 0.074 on the same cells, which widens the spread further. The
BCH(63, $k$) family offers only fixed steps between the two designs:
$k=30$ ($t=6$), 24 ($t=7$), and 18 ($t=10$). None of the
intermediate radii covers the measured spread with margin, and the two
extra payload bits of $k=18$ add no meaningful capacity. The floor is
therefore $k=16$ with $t=11$, the largest correction radius the
family offers above the measured distribution; that margin is what
carries the exact 16-bit recovery through the matched attack. Theoretical coding limits for robust
watermarking~\cite{francati2026codinglimits} bound what any code can
promise at this payload size.

\subsection{Extending the Carrier Band}
\label{sec:extend}

The 32-bit configuration widens the annulus from $r \in [12, 28)$ to
$r \in [12, 31)$, which raises the folded grid to 156 cells, of which
126 carry two BCH(63,16) codewords with the same code and the same
correction radius as the 16-bit configuration. The extension changes no
embed-side mechanism; on the read side, the gate threshold is
recalibrated at the same 1\% false-positive rate and the learned
per-cell decoder is retrained for the wider grid. The selection of the
wider grid and its per-cell survival under NFPA are given in
Appendix~B.

\section{Evaluation}
\label{sec:evaluation}

\subsection{Experimental Setup}

All experiments use the frozen pipeline of Section~\ref{sec:method},
one NVIDIA H100 GPU (80~GB), and $n=1000$ images per method or attack
configuration unless a different $n$ is given. Every constant of the
frozen operating point is listed in Appendix~H. NFPA follows the
authors' reference code~\cite{qiu2025nfpa} with identical
configuration across every method.

\subsection{Image Sources}

\begin{figure}[!ht]
\centering
\includegraphics[width=0.85\linewidth]{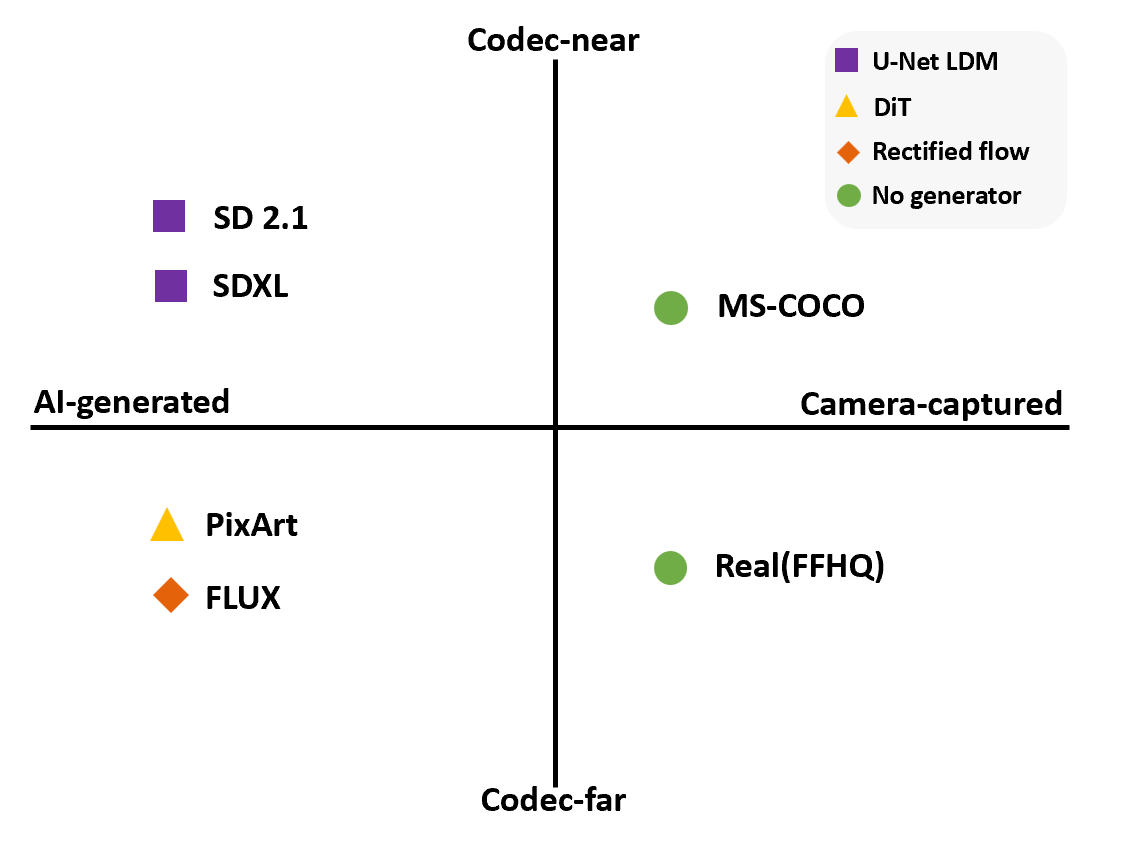}
\caption{The six image sources on the two coverage axes: origin
(AI-generated or camera-captured) and distance to the frozen codec.}
\label{fig:sources}
\end{figure}

For evaluation, six image sources are selected to cover the deployment
space along the two axes that decide how hard an image is for a
post-hoc method built on a frozen codec: where the image comes from,
and how close its distribution lies to that codec. Two of the six sources are real-image datasets, MS-COCO and FFHQ, from which 1000 evaluation images each are sampled. The other four are generative models, SD 2.1, SDXL, Flux.1, and PixArt, which this work uses to generate 1000 evaluation images each. Images generated with SD 2.1~\cite{rombach2022ldm} and SDXL~\cite{podell2024sdxl} are codec-near, since both models belong to the codec's U-Net latent diffusion family. Images generated with Flux.1~\cite{bfl2024flux}, a rectified-flow transformer, and PixArt~\cite{chen2024pixart}, a diffusion transformer,
are codec-far. MS-COCO~\cite{lin2014coco} natural
scenes are camera-captured and reconstruct well;
FFHQ~\cite{karras2019stylegan} face photographs are camera-captured,
lie farthest from the codec, and make fidelity errors most visible.
Fig.~\ref{fig:sources} places each source on these two axes.
Source-agnostic behavior is only credible when every region is
measured.

\begin{table}[!ht]
\caption{Image sources: statistics and selection protocol for six image sources.}
\label{tab:sources}
\centering
\footnotesize
\setlength{\tabcolsep}{2.8pt}
\begin{tabular}{l l l l}
\hline
Source & Type (year) & Size & Selection (frozen) \\
\hline
SD 2.1  & U-Net LDM(2022)        & 1K(self-generated) & seeded\\
SDXL    & U-Net LDM(2023)        & 1K(self-generated) & seeded \\
Flux.1  & Flow transformer(2024) & 1K(self-generated) & seeded\\
PixArt  & DiT(2024)              & 1K(self-generated) & seeded\\
MS-COCO & Photographs(2017)      & 1K(from 118K)      & seeded random\\
FFHQ    & Face photos(2019)      & 1K(from 70K)       & seeded random\\
\hline
\end{tabular}
\end{table}

Table~\ref{tab:sources} lists the statistics and selection protocol of
each source. For the two real-image datasets, MS-COCO and FFHQ, the $n=1000$ evaluation images are drawn uniformly at random from the full dataset with a fixed
seed, and the selected identifier lists are frozen in a manifest before
any embedding or evaluation; images used in any earlier calibration or
training stage are excluded, so no evaluation image is seen twice. For
the four generative sources, the evaluation images are generated from
one shared prompt list, drawn from MS-COCO captions of images excluded
from the COCO source; the captions span the full object and scene
diversity of MS-COCO, so the generated sources are not confined to a
narrow content style. The seed of image $i$ in a source is $s_0 + i$,
where $s_0$ is a per-source base seed recorded in the manifest, so
every image is regenerable from its manifest row alone; the generation
parameters are frozen in the same manifest.

\subsection{Evaluation Metrics}

\label{sec:metrics}
Detection is scored against a threshold $\tau$ calibrated to a 1\% false-positive rate on held-out clean images and frozen before evaluation. The true-positive
rate is the fraction of watermarked-then-attacked images whose detection
statistic $s(x)$, computed on an image $x$, reaches the threshold,
\begin{equation}
\mathrm{TPR} = \frac{N_{\mathrm{det}}}{N_{\mathrm{wm}}},
\label{eq:tpr}
\end{equation}
where $N_{\mathrm{wm}}$ is the number of watermarked images and
$N_{\mathrm{det}}$ the number among them detected, that is, with $s(x) \ge \tau$. The
false-positive rate is the fraction of clean, never-watermarked images
that the same threshold accepts,
\begin{equation}
\mathrm{FPR} = \frac{N_{\mathrm{fp}}}{N_{\mathrm{clean}}},
\label{eq:fpr}
\end{equation}
where $N_{\mathrm{clean}}$ is the number of clean images and
$N_{\mathrm{fp}}$ the number among them with $s(x) \ge \tau$. Each
$\tau$ is set so that $\mathrm{FPR} = 1\%$ on the calibration
null; the measured FPR on the held-out null is 0.015, and detection is reported as TPR at that operating point. Extraction is scored per image against the embedded payload. Let $p_i$ be the payload embedded in the $i$-th watermarked image and $\hat{p}_i = D(A(x_{b,i}))$ the decoder output after the attack, either a $k$-bit word or the absence report $\bot$. The exact-recovery
rate $R_{\mathrm{exact}}$ is the fraction of attacked watermarked images whose payload is returned without error,
\begin{equation}
   R_{\mathrm{exact}} = \frac{N_{\mathrm{exact}}}{N_{\mathrm{wm}}}, \qquad
   N_{\mathrm{exact}} = \big|\{\, i : \hat{p}_i = p_i \,\}\big|,
\label{eq:er}
\end{equation}
where $N_{\mathrm{wm}}$ is the same denominator as in \eqref{eq:tpr}, so
an absence report and a wrong payload both count as failures. For the proposed system, $R_{\mathrm{exact}} \le
\mathrm{TPR}$ by construction, because a payload is released only after
the gate passes, as described in Section~\ref{sec:decoder}. All rates carry Wilson 95\% confidence intervals.

Fidelity is scored between the original and watermarked image with
PSNR, SSIM, LPIPS~\cite{zhang2018lpips} with the AlexNet backbone, CLIP
similarity, and FID, as defined in Appendix~C.

\textit{Baselines.} The baseline comparison covers the two post-hoc
families as only post-hoc methods can mark the same input images across
all six sources. ZoDiac~\cite{zhang2024zodiac} represents the
per-image-optimized latent post-hoc family and detects a zero-bit mark.
VINE-R~\cite{lu2025vine} represents the adversarially trained learned
family and carries 100 bits. Both are measured on every source, which
matches the source-agnostic claim of this work.
The eight schemes of the attack authors' evaluation, including
Tree-Ring and Stable Signature, are already reported removed by NFPA
at an average detection rate of 0.04~\cite{qiu2025nfpa}; this work
measures the two post-hoc frameworks outside that evaluation.

\textit{Machine Learning Components and Disjoint Data Splits.} Embedding and detection are training-free, and the single learned
component is an optional per-cell decoder: one shared two-layer MLP
applied per cell with a per-cell affine calibration, trained with
binary cross-entropy on signed cell scores under matched-attack,
mismatched-attack, and clean augmentation. Data splits are disjoint by
construction: the 63-cell subset comes from a ranking split consumed
once and frozen; decoder training and model selection use a training
split with validation carved by image; the evaluation split is used
exactly once, with no iteration. The training unit of the decoder is
the cell reading rather than the image, so the 320 training images
yield 84{,}480 readings for a model of a few hundred parameters.
Table~\ref{tab:splits} lists the number of images in each split, and
Appendix~D shows the frozen artifact
each split produces.

\begin{table}[!t]
\caption{Data splits and the frozen artifact each produces. No image appears in more than one split.}
\label{tab:splits}
\centering
\footnotesize
\setlength{\tabcolsep}{4.3pt}
\begin{tabular}{l l r l}
\hline
Split & Source & Images & Frozen artifact \\
\hline
Ranking       & SD 2.1       & 160  & cell subset \\
Decoder train & SD 2.1 + SDXL & \makecell[tr]{320\\ } & per-cell decoder \\
Decoder val.  & from train      & 80 & model selection \\
Null calib.   & MS-COCO         & 1000 & threshold $\tau$ \\
Evaluation    & six sources     & 6000 & -- \\
\hline
\end{tabular}
\end{table}

\subsection{Experiment Results: Source-Agnostic Robustness Under NFPA
}
The 16-bit exact-recovery rate
after NFPA is reported in Table~\ref{tab:sixsource}, at $n = 1000$ per source, through the source-blind
frozen pipeline, with Wilson intervals. It is observed that the exact-recovery rate
stays between 0.860 and 0.992 across the six sources. The two
camera-captured sources, MS-COCO and FFHQ, reach the highest rates;
the lowest rates are on the codec-far generative models, Flux.1 and
PixArt. These rates are gated, and the gate withholds a small fraction of correctly decodable payloads, largest on Flux.1.

\begin{table}[!t]
\caption{Gated exact-recovery rate of the 16-bit payload after NFPA
on the six sources; SD 2.1 through the hard-decision path, the other
sources through the decoder-assisted path.}
\label{tab:sixsource}
\centering
\small
\setlength{\tabcolsep}{4.5pt}
\begin{tabular}{l c c}
\hline
Image source & \makecell[c]{Exact-recovery\\rate (16-bit)}& 95\% CI \\
\hline
SD 2.1 generations  & 0.935 & [0.918, 0.949] \\
SDXL generations    & 0.919 & [0.900, 0.934] \\
Flux.1 generations  & 0.860 & [0.837, 0.880] \\
PixArt generations  & 0.892 & [0.871, 0.910] \\
COCO-content images & 0.988 & [0.979, 0.993] \\
Real photographs    & 0.992 & [0.984, 0.996] \\
\hline
\end{tabular}
\end{table}

\begin{figure}[!ht]
\centering
\includegraphics[width=0.85\columnwidth]{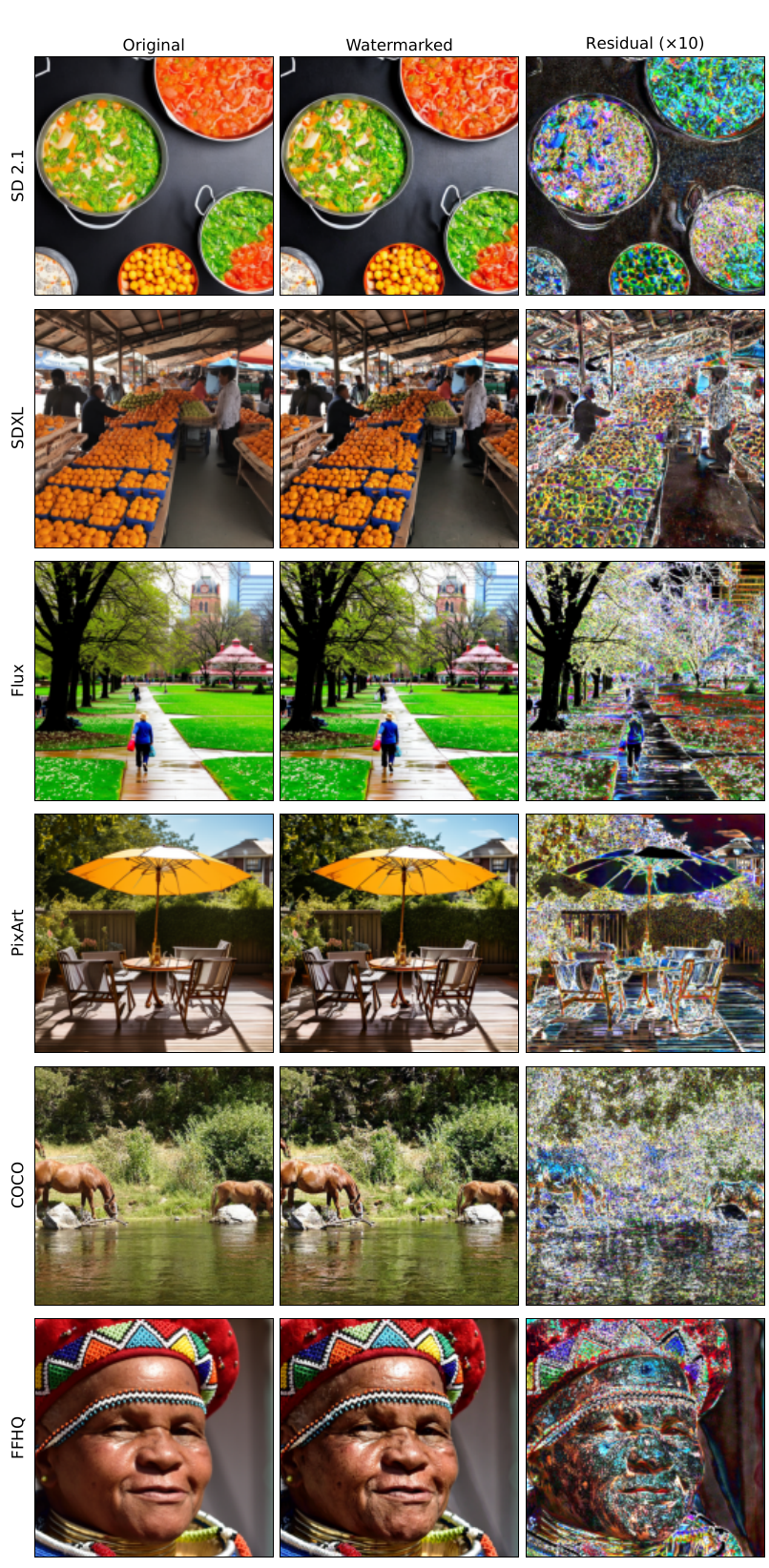}
\caption{Watermarked results on the six sources (rows: SD 2.1, SDXL,
Flux.1, PixArt, COCO, FFHQ); columns: original, watermarked, residual
($\times 10$).}
\label{fig:qualitative}
\end{figure}

Fig.~\ref{fig:qualitative} shows watermarked outputs next to their originals, with the residual amplified ten times for display. From the figure, it is observed that the residual concentrates in textured regions and leaves flat areas untouched, and no watermark structure is visible in the output itself; the appearance is consistent across generated and photographic sources.

\subsection{Mathematical and Empirical Verification}
\label{sec:verification}
Four checks verify the security-relevant properties of the design. The first is a mathematical property of the carrier; the other three pair a mathematical fact with a measurement from the frozen pipeline.

\textit{1) Carrier invariance.} A spatial shift of the latent by a
vector $s$ multiplies every spectral value by a unit-magnitude phase
factor and leaves $|F(u)|$ unchanged, which is the standard shift
property of the discrete Fourier transform. The carrier therefore cannot
be displaced by translation. 

\textit{2) Hermitian constraint and folding.} The folding necessity can
be stated as a proposition. Let the latent channel be real-valued and
let two antipodal spectral cells carry independent random bits. After
magnitude scaling and inverse transform with real projection, the
expected per-pair decision margin is zero whenever the pair carries
opposite bits. The reason is that the real projection averages the
conjugate pair's gains, and opposite bits give gains $1+d$ and $1-d$
whose average is 1, which erases the written difference. Folding assigns both members one bit, so the average preserves the
gain. The unfolded construction loses the margin on every opposite-bit pair, with a clean-read raw bit-error rate of 0.30 to 0.31 against 0.001 to 0.009 when folded, as given in Appendix~E; a concurrent work reports the same necessity from its own ablation~\cite{lee2026phasemark}.

\textit{3) Code-level accept bounds.} For a uniformly random 63-bit
word, the accept probability of the floor code BCH(63,16) at $t=11$ is
$2^{16} \cdot \sum_{i=0}^{11} \binom{63}{i} / 2^{63} \approx 0.0055$. The hard-decision path's measured
false-accept rate on real unmarked images is 0.001, as Table~\ref{tab:forgery}
shows, below its bound because real null reads are not uniformly
random. Candidate search multiplies these rates, as analyzed in
Section~\ref{sec:multiplicity}.

\textit{4) Frozen threshold and statistical treatment.} The gate
threshold is calibrated on a held-out null set at the 1\% false-positive
rate and frozen before any evaluation. An independent recalibration on
a fresh null set reproduced the threshold within 0.001, so the null
distribution of the ring statistic is stable. All reported rates carry
Wilson 95\% binomial confidence intervals.

\subsection{Baseline Methods and Per-Method Calibration}

The cross-source baseline comparison covers the two post-hoc baselines
on all six sources, with $n=1000$ per source. Images are staged according to each baseline's own detection convention. Thresholds are recalibrated per source and per method, because the detection statistics lie on different scales and the published default threshold of one baseline would exceed 1\% FPR on these images; the false-positive rate is thereby held equal across methods, so TPR is compared at one common operating point.

\subsection{Detection after the Next-Frame Prediction Attack}
\label{sec:baseline-nfpa}
The six-source baseline comparison of Table~\ref{tab:crosssource} covers
the post-hoc methods. The ZoDiac and VINE-R values are, the first reported measurements of these methods
under NFPA. VINE-R's attacked bit accuracy is 0.512 against a
null of 0.501, that is, the level of a random guess, which shows that NFPA erases the signal
rather than attenuating it. ZoDiac and the proposed system marked byte-identical
input images; the proposed system therefore not only outperforms both baselines on
detection under NFPA but also returns an exact multi-bit payload
through the same attacked reads, at 0.935 (95\% CI [0.918, 0.949]) for
the 16-bit configuration: ZoDiac carries no payload to recover, and
VINE-R's 100-bit payload reads at the level of a random guess after NFPA. Neither per-image optimization at embed time (ZoDiac) nor adversarially trained encoder-decoder hardening (VINE-R) provides robustness against NFPA; the warp-invariant magnitude carrier of the proposed system does.

\begin{table}[!t]
\caption{Cross-source detection, three methods on six sources. ZoDiac
is measured at its native $512 \times 512$ resolution; Wilson 95\%
half-width at most $\pm 0.031$ per cell.}
\label{tab:crosssource}
\centering
\small
\begin{tabular}{l c c c}
\hline
 & \multicolumn{3}{c}{TPR@1\%FPR after NFPA} \\
\cline{2-4}
Image source & ZoDiac & VINE-R & Ours \\
\hline
SD 2.1  & 0.088 & 0.038 & 0.985 \\
SDXL    & 0.040 & 0.008 & 0.962 \\
Flux.1  & 0.028 & 0.002 & 0.900 \\
PixArt  & 0.014 & 0.003 & 0.942 \\
COCO    & 0.030 & 0.008 & 0.995 \\
FFHQ    & 0.069 & 0.004 & 0.997 \\
\hline
\end{tabular}
\end{table}
Against the watermarked image, the attacked image has a median PSNR of
9.95 to 12.32~dB across the six sources, with per-source values in
Appendix~F. The severity is uniform
across methods, and the images of the proposed system receive an equal or stronger
distortion than the baseline images, so the detection gap of
Table~\ref{tab:crosssource} reflects the methods' robustness under one
shared attack strength.
\subsection{Fidelity jointly with Robustness}
\label{sec:fidelity}

The fidelity comparison across all six image sources is reported in
Table~\ref{tab:fidelity} jointly with the robustness column, at
$n=1000$ per cell, with the per-cell median as the reported quantity. The fidelity cost of the proposed system can be set directly against its
robustness gain. On SD 2.1 images, the proposed system gives up 5.2 FID points
and 0.05 LPIPS against ZoDiac and gains an $11.2\times$ detection
advantage under NFPA; its LPIPS of 0.0991 is close to the value of
0.09 that ZoDiac reports for its own output on MS-COCO~\cite{zhang2024zodiac},
so the added robustness does not come from a collapse in perceptual
quality.

\begin{table*}[!t]
\caption{Per-method fidelity and robustness range across the six
sources. CLIP: ViT-B/32; FID: clean mode. Ours and ZoDiac use the $512 \times 512$ rendition, VINE-R the native original.}
\label{tab:fidelity}
\centering
\small
\begin{tabular}{l c c c c c c}
\hline
Method & PSNR (dB) & SSIM & LPIPS & CLIP & FID & TPR after NFPA \\
\hline
Ours & 24.58-27.99 & 0.802-0.867 & 0.084-0.134 & 0.962-0.988 & 14.8-32.8 & 0.900-0.997 \\
VINE-R   & 33.80-36.25 & 0.989-0.994 & 0.002-0.014 & 0.991-0.998 & 0.8-4.3   & 0.002-0.038 \\
ZoDiac   & 26.33-29.51 & 0.920-0.942 & 0.051-0.071 & 0.980-0.991 & 9.7-13.5  & 0.014-0.088 \\
\hline
\end{tabular}
\end{table*}

\begin{figure*}[!t]
\centering
\includegraphics[width=0.75\textwidth]{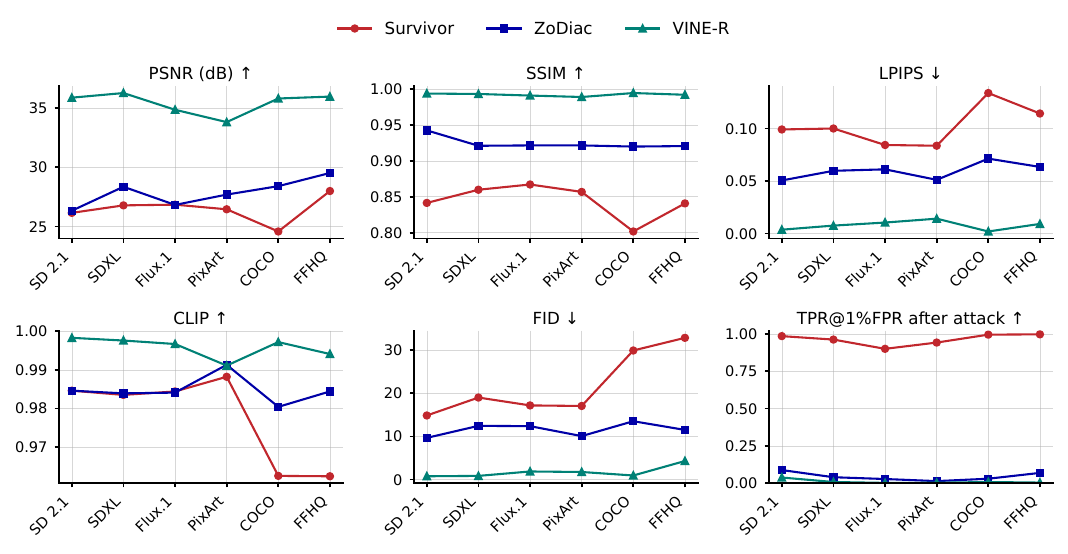}
\caption{Fidelity and robustness of the three methods on the six image sources, per metric.}
\label{fig:panels}
\end{figure*}

Fig.~\ref{fig:panels} shows the fidelity and the robustness of the three methods on the six image sources. On fidelity, VINE-R performs best on all five metrics, ZoDiac is second, and the proposed system  is third. However, on robustness under NFPA, our proposed system performs best with a detection rate of 0.900 to 0.997, ZoDiac is second at 0.014 to 0.088, and VINE-R is the weakest at 0.002 to 0.038. The proposed system has a fidelity cost, but its outputs stay semantically faithful, with CLIP at 0.96 or higher on every source. According to the results, each method occupies a different point on the fidelity-robustness trade-off: VINE-R gives the best fidelity and the weakest robustness, ZoDiac lies between the two on both, and the proposed system accepts the largest fidelity cost in exchange for being the only method whose watermark remains detectable after NFPA.

\subsection{Computational Cost}

The embedding cost of the three methods is reported in
Table~\ref{tab:cost}; The proposed system's detection costs about 0.6~s per image.
Speed does not predict robustness: VINE-R, the fastest embedder, is the
least robust under NFPA, and ZoDiac, the slowest embedder by an order
of magnitude because of its per-image optimization, does not survive
NFPA either.

\begin{table}[!ht]
\caption{Embedding cost per image on one H100 GPU. The cost of the proposed system is
amortized over the depth schedule.}
\label{tab:cost}
\centering
\small
\setlength{\tabcolsep}{4pt}
\begin{tabular}{l r l}
\hline
Method & Embed (s/image) & Mechanism \\
\hline
VINE-R   & 0.17  & learned encoder, one pass \\
Ours & 11.5  & inversion + residual transplant \\
ZoDiac   & 236   & per-image optimization \\
\hline
\end{tabular}
\end{table}

\section{Analysis and Discussion}
\label{sec:analysis}
In this section, we analyze and discuss what the measurements reveal
about why the system works.  The first three subsections examine whether the output of the decoder can be trusted, that is, the false-accept and forgery behavior. The next two widen the attack surface beyond
NFPA: the standard removal attacks, the regeneration family from its
mildest to its most destructive form, the fail-safe behavior when a
watermark is genuinely gone, and the mechanism that explains which
attacks the carrier survives and why. We then discuss the 32-bit
configuration, which doubles the payload and shows what that costs in
image quality.

\subsection{Gate-Controlled Acceptance}
The decoder-assisted path is not self-gating: under a mismatched
attacker, ungated decoding from decoder scores accepted wrong words in
23 of 80 cases. Gate-first decoding removes this
failure mode; the gated read produced zero wrong accepts in the same
setting. The hard-decision decode is self-gating, and its false-accept probability stays below one percent, with one
exception quantified next.

\subsection{Multiplicity-Adjusted Acceptance}
\label{sec:multiplicity}
Candidate search changes the false-accept arithmetic, because every
candidate is one more chance to accept a wrong word: under the
78-to-90-candidate geometric search, the measured wrong-accept rate rose
to 0.7\% (34 of 5000 reads). The variant-agreement filter reduces this
to about 0.2\%. 

\subsection{Forgery Resistance and the Copy-Attack Boundary}

Here, four forgery classes are analyzed: random unmarked images,
search-assisted null reads, attacker-chosen payloads, and the copy
attack. The first three fail against the layered read path: the gate
holds the false-positive rate at its calibrated operating point, the
extraction stage rejects gate passes that carry no decodable word, and
an attacker-chosen payload must form a valid 63-bit codeword, which a
random word almost never does. The copy attack, in which a watermark
residual is transplanted from a marked image onto a different image, is
the strongest class.
The measurements for all four classes are listed in
Table~\ref{tab:forgery}. Random unmarked images pass the detection gate at 0.015; the extraction stage rejected
14 of those 15 gate passes, leaving one end-to-end false accept
(0.001), and the accepted word is a random codeword that an attacker
cannot choose. The full search-assisted read stays at 0.007. The single
natural image with the highest clean detection score makes the
fail-safe concrete: its gate score rises from 0.352 to 0.60 under the
candidate search, yet the read returns no payload, because extraction
refuses whatever detection cannot confirm.

The copy attack is bounded rather than eliminated: its strongest
measured variant succeeds on 26\% of attempts, and the transferred
payload is the donor's (0.98 of accepted cases), not one the attacker
selects. The accepted transplants really do reconstruct a readable mark
in the recipient image's inversion; the decoder answers whether a mark
is present, never which image it was made for. The attack requires both
the marked image and the exact clean original, so its measured rate is
a ceiling, and the precondition fails when the original images are not
published.

\begin{table}[!ht]
\caption{False-positive and forgery measurements at the 1\% operating point; lower is better. The copy-attack rate exceeds its acceptable range and marks the measured security boundary.}
\label{tab:forgery}
\centering
\small
\setlength{\tabcolsep}{4.5pt}
\begin{tabular}{@{}l c c c@{}}
\hline
Measurement & $n$ & Value & \makecell{Acceptable range} \\
\hline
FPR, plain read & 1000 & 0.015 & 0.005--0.02 \\
Payload false accept, plain read & 1000 & 0.001 & $< 0.005$ \\
FPR, search-assisted read & 1000 & 0.007 & $\le 0.01$ \\
Copy-attack success rate & 200 & 0.26 & $\le 0.02$ \\
\hline
\end{tabular}
\end{table}
\subsection{Robustness under Standard Attacks}

The thirteen valumetric configurations at $n=1000$ each under the
plain read, together with the five geometric transforms under the
synchronization-assisted read, are reported in Table~\ref{tab:standard}.
The weakest configuration is Gaussian noise at $\sigma=0.05$, at 0.863
[0.840, 0.883]. The gate is never the bottleneck, since the largest gap
between the gated and the diagnostic ungated read is 0.014.
\setlength{\tabcolsep}{3.1pt}

Plain reading fails under geometric transforms because DDIM inversion
is neither rotation- nor scale-equivariant. A sync-assisted read
searches a candidate set of a horizontal flip, a dense
integer-degree rotation grid with $\pm 1^{\circ}$ refinement, and crop
re-centering. Cropped candidates re-extend under three pad modes
(reflect, edge, mean-fill) and are read as the three-pad average, since
reflect padding alone injects spurious spectral periodicity and
performs worst. Under candidate search, the decoder adds a
variant-agreement filter to hold the false-accept rate down. All
sync-assisted numbers carry that label, while the plain read stays the
default.

\begin{table}[!ht]
\caption{Robustness under standard attacks, 16-bit configuration. The plain read returns 0.000 on every geometric transform; crop-75\% uses the three-pad read (single-pad 0.508).}
\label{tab:standard}
\centering
\setlength{\tabcolsep}{3.5pt}
\small
\begin{tabular}{l c c}
\hline
Attack & \makecell{Exact-recovery rate\\(16-bit)} & 95\% CI \\
\hline
Identity (no attack) & 1.000 & [0.996, 1.000] \\
\multicolumn{3}{l}{\textit{JPEG Compression}} \\
\quad JPEG, quality 90 & 1.000 & [0.996, 1.000] \\
\quad JPEG, quality 70 & 0.991 & [0.983, 0.995] \\
\quad JPEG, quality 50 & 0.957 & [0.943, 0.968] \\
\quad JPEG, quality 30 & 0.866 & [0.843, 0.886] \\
\multicolumn{3}{l}{\textit{Resize}} \\
\quad Resize 0.75 & 1.000 & [0.996, 1.000] \\
\quad Resize 0.50 & 1.000 & [0.996, 1.000] \\
\multicolumn{3}{l}{\textit{Blur}} \\
\quad Gaussian blur $\sigma = 1$ & 1.000 & [0.996, 1.000] \\
\quad Gaussian blur $\sigma = 2$ & 0.985 & [0.975, 0.991] \\
\multicolumn{3}{l}{\textit{Noise}} \\
\quad Gaussian noise 0.02 & 0.986 & [0.977, 0.992] \\
\quad Gaussian noise 0.05 & 0.863 & [0.840, 0.883] \\
Brightness & 1.000 & [0.996, 1.000] \\
Contrast & 0.999 & [0.994, 1.000] \\
\multicolumn{3}{l}{\textit{Geometric (sync-assisted read)}} \\
\quad Flip & 0.998 & [0.993, 0.999] \\
\quad Rotation $5^{\circ}$ & 0.992 & [0.984, 0.996] \\
\quad Rotation $15^{\circ}$ & 0.988 & [0.979, 0.993] \\
\quad Center-crop 0.90 & 0.997 & [0.991, 0.999] \\
\quad Center-crop 0.75 & 0.923 & [0.905, 0.938] \\
\hline
\end{tabular}
\end{table}

SynTag reaches geometric robustness inside a generation-time framework
by injecting a synchronization tag at embed time~\cite{fang2025syntag}.
The sync-assisted read described above is the read-side counterpart which
changes nothing at embed time, stays post-hoc, and its
search-multiplicity false-accept cost is measured and mitigated.

\subsection{Robustness under Regeneration Attacks}

Regeneration attacks span a spectrum defined by how much of the source
latent they carry forward. At one end, deterministic
inversion-reconstruction and mild diffusion regeneration keep the source
latent; at the other end, full resynthesis discards it. The evaluation
instantiates the spectrum with the standard attacks of the literature:
VAE regeneration through two learned compression
models~\cite{balle2018hyperprior,cheng2020learned} at several qualities,
diffusion regeneration in the SDEdit style~\cite{meng2022sdedit} at two
noise depths, deterministic inversion-reconstruction, and
CtrlRegen~\cite{liu2025ctrlregen}, which regenerates from clean noise
under edge and semantic guidance only. Each configuration uses $n = 1000$ and the same frozen read chain as the valumetric attacks.

\begin{figure}[!t]
\centering
\includegraphics[width=0.85\columnwidth]{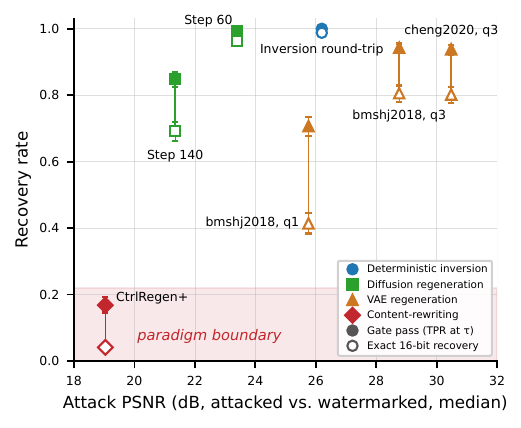}
\caption{Regeneration boundary across the seven configurations of
Table~\ref{tab:regen}: filled markers show gate pass rate, open markers
exact-recovery rate, and error bars Wilson 95\% intervals.}
\label{fig:regenboundary}
\end{figure}

\begin{table*}[!t]
\caption{Regeneration attacks, authors' official implementations.
Attack PSNR is the median against the watermarked image.}
\label{tab:regen}
\centering
\small
\begin{tabular}{l c c c c}
\hline
Attack configuration & Attack PSNR (dB) & Gate pass (TPR at $\tau$) &
\makecell{Exact-recovery\\rate (16-bit)} & 95\% CI \\
\hline
\multicolumn{5}{l}{\textit{Deterministic inversion regeneration}} \\
DPM-Solver inversion round-trip, 25 steps & 26.20 & 1.000 & 0.988 & [0.979, 0.993] \\
\multicolumn{5}{l}{\textit{Diffusion regeneration}} \\
Stable Diffusion regeneration~\cite{meng2022sdedit}, noise step 60 & 23.39 & 0.994 & 0.964 & [0.951, 0.974] \\
Stable Diffusion regeneration~\cite{meng2022sdedit}, noise step 140 & 21.35 & 0.849 & 0.692 & [0.663, 0.720] \\
\multicolumn{5}{l}{\textit{VAE regeneration}} \\
Factorized-Prior VAE (bmshj2018)~\cite{balle2018hyperprior}, quality 3 & 28.76 & 0.943 & 0.806 & [0.780, 0.829] \\
Gaussian-Mixture VAE (cheng2020)~\cite{cheng2020learned}, quality 3 & 30.48 & 0.938 & 0.802 & [0.776, 0.826] \\
Factorized-Prior VAE (bmshj2018)~\cite{balle2018hyperprior}, quality 1 & 25.76 & 0.707 & 0.414 & [0.384, 0.445] \\
\multicolumn{5}{l}{\textit{Content-rewriting regeneration}} \\
CtrlRegen+~\cite{liu2025ctrlregen}, authors' default strength (step $= 0.5$) & 19.04 & 0.168 & 0.041 & [0.030, 0.055] \\
\hline
\end{tabular}
\end{table*}
The mechanism described below predicts the split, and the measurements
confirm it. Survival tracks the attack's domain, not its distortion
magnitude, since the lowest-quality VAE configuration distorts to 25.76~dB
and reads at 0.414, while the deterministic round-trip at a nearly
identical 26.20~dB reads at 0.988, as shown in Table~\ref{tab:regen}.
Full resynthesis triggers the fail-safe path, in which the gate reports absence
and withholds the payload rather than releasing a wrong one, and the
ungated diagnostic read (0.062) exceeds the gated rate (0.041), so the
gate withholds borderline decodes. The surviving tail is real, since 41 of
1000 payloads fully decode under the ``+'' variant's partial-noise
regime. The proposed system is robust to latent-carrying regeneration, including
its adversarially warped strongest member; full semantic resynthesis
defeats every pixel-anchored watermark, which is a boundary of the
watermark paradigm rather than of this design.
Fig.~\ref{fig:regenboundary} shows the regeneration boundary across the seven configurations.

The two classes of this spectrum differ in what they carry across the
attack channel. Latent-carrying attacks, that is, deterministic
inversion round-trips, VAE compression, diffusion regeneration at any
noise depth, and the adversarially warped next-frame prediction attack,
start from the marked image's own latent, however perturbed. The
written magnitude structure is carried by that latent, therefore a
magnitude-domain carrier survives in proportion to how much latent
structure the attack preserves, not to the pixel
distortion it inflicts. Content-rewriting attacks, that is, full
resynthesis from clean noise under semantic and edge guidance, carry no
latent; only edges and semantic features cross the channel, and
no pixel-anchored watermark can cross with
them. 

\subsection{The 32-Bit Configuration: Capacity and Fidelity}
\label{sec:bit32}
Two configurations are reported because capacity, fidelity, and
robustness trade along one measured axis on this carrier. The 16-bit
configuration holds the fidelity operating point. The 32-bit
configuration doubles the payload on the same frozen carrier. Reporting both configurations shows two points on the trade-off instead of a single point. This section presents the
recovery of the 32-bit configuration together with its fidelity.

The 32-bit configuration was evaluated on the same protocol as the 16-bit configuration, with every threshold frozen before the run. The 32-bit exact-recovery rate through the decoder-assisted path reaches at least 0.975 in
every source; the lowest is Flux.1 at 0.975 [0.963, 0.983]. The
zero-bit gate holds a true-positive rate of 0.995--1.000 at 1\%
false-positive rate across the sources. The per-source rates are listed in Appendix~G. The attack severity matches the 16-bit
measurement, since the attacked-image PSNR against the watermarked
image is 10.1 to 12.3~dB across the five measured sources. Table~\ref{tab:fidelity32} reports the fidelity cost of the
32-bit configuration
per source, jointly with its robustness. Against the 16-bit values of Table~\ref{tab:fidelity}, the payload cost
is 3.0 to 4.6~dB of PSNR per source, with higher LPIPS
and FID. The fidelity-robustness coupling holds in all six image sources.

\begin{table}[!ht]
\caption{Fidelity (per-source medians) and exact-recovery rate of the
32-bit configuration at $n = 1000$ per source.}
\label{tab:fidelity32}
\centering
\small
\setlength{\tabcolsep}{5pt}
\begin{tabular}{@{}l c c c c c c@{}}
\hline
Source & PSNR & SSIM & LPIPS & CLIP & FID & Exact-32 \\
\hline
SD 2.1  & 23.15 & 0.751 & 0.175 & 0.968 & 24.4 & 0.998 \\
SDXL    & 22.18 & 0.729 & 0.213 & 0.955 & 35.9 & 0.991 \\
Flux.1  & 23.13 & 0.766 & 0.179 & 0.957 & 32.6 & 0.975 \\
PixArt  & 22.11 & 0.724 & 0.193 & 0.963 & 35.1 & 0.977 \\
COCO    & 20.98 & 0.659 & 0.259 & 0.906 & 50.1 & 0.994 \\
FFHQ    & 24.87 & 0.744 & 0.203 & 0.915 & 51.8 & 1.000 \\
\hline
\end{tabular}
\end{table}

\section{Limitations and Future Work}
\label{sec:limitations}

There are some conditions in which this work falls short. The Flux.1 source is the weakest of the six at $n = 1000$, with detection 0.900 [0.880, 0.917] and exact recovery 0.860 [0.837, 0.880]. A
codec-residual tail produces embed flags on a small fraction of
generated images; the depth schedule reduces it but does not remove it.
Crop at 75\% retains a 7.7\% failure residue in a borderline-error
regime. The copy attack is bounded at a 0.26 ceiling under its strongest precondition. Full-resynthesis regeneration removes the
watermark, as it removes every pixel-anchored watermark; the proposed system reports the absence of the watermark and withholds the payload.

There are some directions that remain for future work. Content binding requires
content-derived bits that stay stable under regeneration-level
variance, and measurement puts the required stability beyond the
roughly 20-bit capacity available. An adaptive, defense-aware attacker
evaluation and a keyed carrier against chosen-payload forgery are the
natural next hardening steps. Inversion-error reduction, that is,
compensation-based forward sampling~\cite{fang2025cosda} and read-side
inversion-error reduction~\cite{wang2025roar}, is orthogonal to the
carrier and could raise the read floor. Payloads beyond 32 bits, and a reader retrained for them, are the remaining direction.

\section{Conclusion}
\label{sec:conclusion}

This work presented a post-hoc, source-agnostic watermarking
system built on a frozen diffusion codec, a Hermitian-folded
Fourier-magnitude carrier, a residual-transplant output path, a
self-checking depth-controlled embedder, and a fail-safe gate-first
two-path decoder.

Under the strongest latent-carrying regeneration attack, NFPA, our proposed system  reaches a detection rate (TPR at 1\% FPR) of 0.985 [0.975, 0.991] on SD 2.1 images. On the same images, the two post-hoc baselines reach 0.088 for ZoDiac and 0.038 for VINE-R. Our proposed system  recovers the exact 16-bit payload at an exact-recovery rate of 0.935 [0.918, 0.949] through the same attacked reads, and its exact-recovery rate stays between 0.860 and 0.992 across the six image sources at $n = 1000$ each, including real photographs. Neither baseline recovers a payload after NFPA: ZoDiac carries no payload, and VINE-R reads its 100-bit payload at a bit accuracy of 0.512. This source-agnostic behavior is one that no generation-time method can offer.

Regeneration attacks removed the default expectation that invisible watermarks are robust. The measurements here show that robustness against NFPA can be rebuilt on structural grounds, within boundaries that this work has measured and stated: place the watermark where the mechanics of the attack preserve it, and verify the watermark at embed time.

\ifCLASSOPTIONcaptionsoff
  \newpage
\fi

\appendices
\section{Residual Energy Map}            %
\label{supp:residual}

\begin{figure}[H]
\centering
\includegraphics[width=0.85\columnwidth]{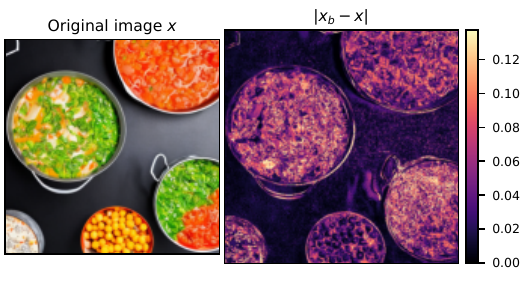}
\caption{Residual energy map $|x_b - x|$ of one example image.}
\label{fig:residual}
\end{figure}

Fig.~\ref{fig:residual} shows the spatial heatmap of $|x_b - x|$ for
one example image; the watermark energy concentrates in the masked
pixel band while image content outside the band stays untouched.

\section{Extending the Carrier Band}     %
\label{supp:extend}

\begin{figure}[!ht]
\centering
\includegraphics[width=0.85\linewidth]{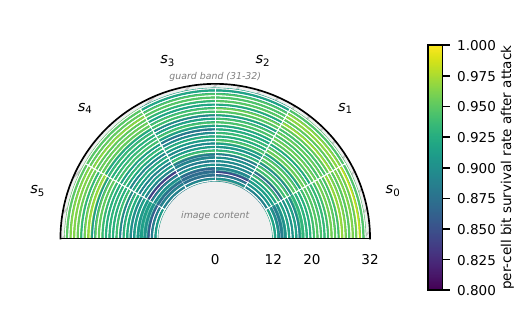}
\caption{Per-cell bit survival rate under NFPA on the extended grid
$r \in [12, 31)$, measured over $n=1000$ attacked images from the
Stable Diffusion 2.1 source; the four recovered outer bands carry the
32-bit configuration. The inner disc is never written; the hatched band
is the guard band.}
\label{fig:cellsurvival32}
\end{figure}

The carrier band is designed to hold the written watermark in the
Fourier domain. The annulus of the 16-bit configuration ends at radius
28, and the bands from 28 to the grid edge stay unwritten as a guard
band. The original design swept the inner boundary and held the outer
one fixed; this work measured whether the outer boundary can move. The
comparison between the 22-band grid and a 26-band grid on
$r \in [12, 31)$, with the selection criterion fixed in advance,
selected the wider grid. Four recovered radial bands raise the folded
grid to 156 cells, of which 126 carry two BCH(63,16) codewords, that
is, the same code and the same correction radius as the 16-bit
configuration, now carrying 32 payload bits. The remaining outer bands
stay as a narrowed guard band. Fig.~\ref{fig:cellsurvival32} shows the
per-cell survival under NFPA on both grids: panel~(a) the 16-bit grid
on $r \in [12, 28)$, panel~(b) the extended grid on $r \in [12, 31)$.
In panel~(b), the four recovered outer bands survive at rates
comparable to the inner bands, which supports carrying the second
codeword there.

The extension changes no embed-side mechanism: the write, the
composition lock, the residual transplant, and the self-read of
Algorithm~1 run unchanged on the wider cell map. On the
read side, the gate threshold is recalibrated on the held-out null set
at the same 1\% false-positive rate, and the learned per-cell decoder
is retrained for the 156-cell grid under the same disjoint splits.
Section~VI-F reports the measured recovery of this
configuration under NFPA, and its fidelity cost.

\section{Fidelity Metric Definitions}    %
\label{supp:metrics}

The fidelity metrics are defined as follows,
between the original image $x_i$ and its watermarked counterpart
$x_{w,i}$, over the $n$ images of each source. The
peak-signal-to-noise ratio of one pair, in dB, is
\begin{equation}
\mathrm{PSNR}(x_i, x_{w,i}) = 10 \log_{10}
\frac{255^2}{\mathrm{MSE}(x_i, x_{w,i})},
\label{eq:psnr}
\end{equation}
where $\mathrm{MSE}(x_i, x_{w,i})$ is the mean squared pixel error
between the pair. SSIM is the structural similarity index,
\begin{equation}
\mathrm{SSIM}(x_i, x_{w,i}) =
\frac{(2\mu_x \mu_w + C_1)(2\sigma_{xw} + C_2)}
{(\mu_x^2 + \mu_w^2 + C_1)(\sigma_x^2 + \sigma_w^2 + C_2)},
\label{eq:ssim}
\end{equation}
where $\mu$, $\sigma^2$, and $\sigma_{xw}$ are local means, variances,
and covariance of the pair, and $C_1$, $C_2$ are the standard
stabilizing constants. LPIPS~\cite{zhang2018lpips} is the learned
perceptual distance over the layers $l$ of the AlexNet backbone $\phi$,
{\footnotesize
\begin{equation}
\mathrm{LPIPS}(x_i, x_{w,i}) = \sum_{l} \frac{1}{H_l W_l}
\sum_{h,w} \big\| w_l \odot \big( \phi_l(x_i)_{hw} -
\phi_l(x_{w,i})_{hw} \big) \big\|_2^2,
\label{eq:lpips}
\end{equation}}
where $\phi_l(\cdot)_{hw}$ is the feature vector at spatial position
$(h, w)$ of layer $l$, $H_l \times W_l$ is that layer's spatial size,
and $w_l$ are the learned layer weights; lower is closer. CLIP
similarity is the cosine similarity of the CLIP image embeddings
$f(\cdot)$,
\begin{equation}
\mathrm{CLIP}(x_i, x_{w,i}) =
\frac{\langle f(x_i), f(x_{w,i}) \rangle}
{\| f(x_i) \| \, \| f(x_{w,i}) \|}.
\label{eq:clip}
\end{equation}
Each reported value of these four metrics is the per-source mean over
the $n$ pairs. FID differs in form: it is computed once per source
between the original and watermarked image sets as distributions,
\begin{equation}
\mathrm{FID} = \| \mu_o - \mu_w \|_2^2 +
\mathrm{Tr}\big( \Sigma_o + \Sigma_w -
2 (\Sigma_o \Sigma_w)^{1/2} \big),
\label{eq:fid}
\end{equation}
where $(\mu_o, \Sigma_o)$ and $(\mu_w, \Sigma_w)$ are the mean and
covariance of the Inception features of the two sets.

\section{Data Splits}                    %
\begin{figure}[!ht]
\centering
\includegraphics[width=0.80\columnwidth]{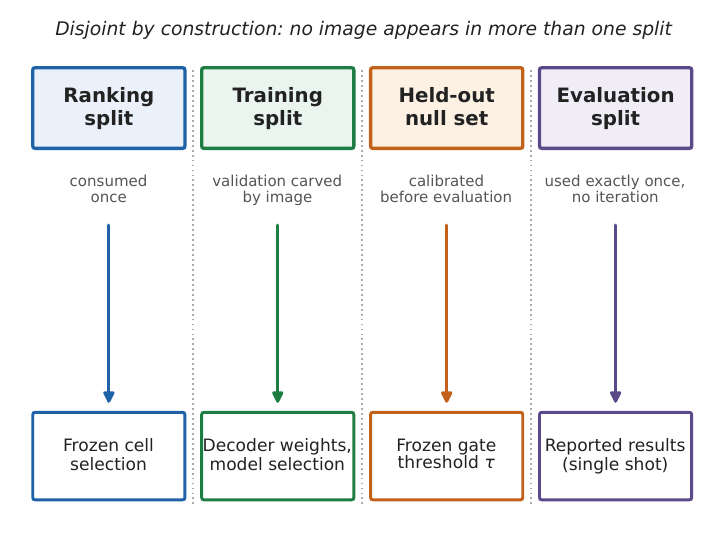}
\caption{Disjoint data splits and the frozen artifact each produces.}
\label{fig:splits}
\end{figure}

\label{supp:splits}
Fig.~\ref{fig:splits} shows the ranking, training, and evaluation
splits and the frozen artifact each produces;
no image appears in more than one split.

\section{Design-Time Studies}            %
\label{supp:design}
\subsection{Folding Ablation}  

\begin{table}[!ht]
\caption{Folding ablation: clean-read raw bit-error rate of the unfolded
and folded carriers under identical settings.}
\label{tab:folding}
\centering
\small
\setlength{\tabcolsep}{4.3pt}
\begin{tabular}{l c c}
\hline
Carrier variant & Raw BER (clean) & \makecell{Exact Watermark\\ Recovery} \\
\hline
Unfolded, angle over $[0, 2\pi)$ & 0.30-0.31 & No \\
Folded, channel 3 (frozen) & 0.001-0.009 & Yes \\
\hline
\end{tabular}
\end{table}

\subsection{Ring-Range Study}    

The ring range $r \in [12, 28)$ was selected by measurement. We varied
the inner and the outer radius of the ring region and measured bit
recovery under NFPA and image quality at each setting, with the
same one hundred images and a fixed embedding strength in every
configuration. Table~\ref{tab:ringrange} reports the ten configurations.
Recovery accuracy stays level for inner radii from 6 to 12 and falls at
15. Image quality improves as the inner radius grows, because low radial
bands carry the global structure of the image. Extending the outer
radius from 28 to 31 raises raw accuracy by about 0.03 and lowers PSNR
by about 2~dB. The deployed range of the 16-bit configuration is the
last setting before the accuracy fall and has the best image quality
among the level settings. The 32-bit configuration revisits this
boundary and takes the wider range: about 0.03 more raw accuracy and
about 2~dB less PSNR supply the cells of the second codeword, and the
recovery and the fidelity cost are reported in Section~\ref{sec:bit32}. The radius 0 is excluded because it is the constant bin of the
spectrum; the radius 31 is the largest value for which the ring region
is complete inside the $64 \times 64$ latent spectrum.

\begin{table}[H]
\caption{Ring-range study: raw per-cell accuracy under NFPA,
training-free readout (mean $\pm$ SD, $n=100$); bold rows adopted.}
\label{tab:ringrange}
\centering
\small
\begin{tabular}{l c c}
\hline
Ring range & Bit accuracy under NFPA & PSNR (dB) \\
\hline
$[3, 28)$  & $0.909 \pm 0.059$ & 22.23 \\
$[6, 28)$  & $0.915 \pm 0.058$ & 22.79 \\
$[9, 28)$  & $0.912 \pm 0.063$ & 23.60 \\
$\mathbf{[12, 28)}$ & $\mathbf{0.903 \pm 0.069}$ & \textbf{24.56} \\
$[15, 28)$ & $0.876 \pm 0.076$ & 25.75 \\
$[3, 31)$  & $0.936 \pm 0.046$ & 20.38 \\
$[6, 31)$  & $0.944 \pm 0.043$ & 20.93 \\
$[9, 31)$  & $0.941 \pm 0.052$ & 21.65 \\
$\mathbf{[12, 31)}$ & $\mathbf{0.937 \pm 0.056}$ & \textbf{22.28} \\
$[15, 31)$ & $0.921 \pm 0.061$ & 23.52 \\
\hline
\end{tabular}
\end{table}        %

\section{Attacked-Image Fidelity}        %
\label{supp:attackfid}
Table~\ref{tab:attackfid} gives the fidelity of the attacked image against the watermarked image for the 16-bit configuration, at $n=1000$ per source.
\begin{table}[!ht]
\caption{Attacked-image fidelity of the 16-bit configuration.}
\label{tab:attackfid}
\centering
\small
\begin{tabular}{l c c c c}
\hline
Image source & PSNR (dB) & SSIM & LPIPS & FID \\
\hline
SD 2.1  & 9.95  & 0.1852 & 0.5209 & 30.86 \\
SDXL    & 11.32 & 0.2165 & 0.5600 & 48.02 \\
Flux.1  & 10.77 & 0.2568 & 0.5514 & 42.85 \\
PixArt  & 10.57 & 0.2299 & 0.5561 & 41.66 \\
COCO    & 11.30 & 0.1613 & 0.5615 & 63.68 \\
FFHQ    & 12.32 & 0.2471 & 0.5523 & 64.81 \\
\hline
\end{tabular}
\end{table}

\section{Exact 32-Bit Recovery}          %
\label{supp:exact32}

\begin{table}[H]
\caption{Exact 32-bit recovery after NFPA,
$n = 1000$ per source.}
\label{tab:exact32}
\small
\centering
\setlength{\tabcolsep}{4pt}
\begin{tabular}{l c c}
\hline
Image source & \makecell{Exact-recovery rate\\(32-bit, decoder-assisted)} & 95\% CI \\
\hline
SD 2.1 generations  & 0.998 & [0.993, 0.999] \\
SDXL generations    & 0.991 & [0.983, 0.995] \\
Flux.1 generations  & 0.975 & [0.963, 0.983] \\
PixArt generations  & 0.977 & [0.966, 0.985] \\
COCO-content images & 0.994 & [0.987, 0.997] \\
Real photographs    & 1.000 & [0.996, 1.000] \\
\hline
\end{tabular}
\end{table}

\section{Frozen Operating Point}
\label{supp:frozen}
Table~\ref{tab:frozen} lists every constant of the system, frozen
before evaluation and held fixed across all experiments; together with
Algorithms~1 and~2, it carries the full
reproducibility of the system.

\begin{table*}[!ht]
\caption{The frozen operating point of the 16-bit and the 32-bit
configuration. Every constant was frozen before evaluation and held
fixed across all experiments. The self-read floors of the 32-bit
configuration are percentile matches of the 16-bit floors on the
extended-grid self-read distribution, because the ring statistic changes
scale with the cell count.}
\label{tab:frozen}
\centering
\begin{tabular}{l l p{5.2cm} p{5.2cm}}
\hline
Component & Parameter & 16-bit configuration & 32-bit configuration \\
\hline
Codec & Anchor model & Stable Diffusion 2.1 base, frozen, never
fine-tuned & Stable Diffusion 2.1 base, frozen, never fine-tuned \\
Codec & DDIM steps (embed invert / regenerate) & 50 / 50 & 50 / 50 \\
Codec & DDIM steps (decode invert) & 10 & 10 \\
Carrier & Latent channel & 3 & 3 \\
Carrier & Annulus (radial bins) & $r \in [12, 28)$ & $r \in [12, 31)$ \\
Carrier & Cell grid & 22 radial bands $\times$ 6 folded sectors $=$ 132
cells & 26 radial bands $\times$ 6 folded sectors $=$ 156 cells \\
Carrier & Codeword cells & 63 (frozen ranking-split selection); 69 spare
cells balance the global bit count & $126 = 63 + 63$ (frozen
ranking-split selection); 30 spare cells balance the global bit count \\
Embedder & Depth schedule $\Delta$ & $\{0.9, 1.2, 1.5\}$ &
$\{0.9, 1.2, 1.5\}$ \\
Embedder & Composition-lock weight $w$ & 0.9 (cached self-attention
injected at every sampling step) & 0.9 (cached self-attention injected
at every sampling step) \\
Embedder & Residual transplant gain $\beta$ & 1.2 & 1.2 \\
Embedder & Self-read target floor $Y'$ & 0.5438 & 0.8107 \\
Embedder & Self-read hard floor $Y$ & 0.5238 & 0.7839 \\
Decoder & Gate threshold $\tau$ & 0.3330 (held-out null, 1\% FPR;
recalibrated per method and per source in comparisons) & 0.32101
(held-out null, 1\% FPR; recalibrated per method and per source in
comparisons) \\
Decoder & Payload code & BCH(63,16), $t = 11$, one codeword &
BCH(63,16), $t = 11$, two codewords \\
Decoder & Acceptance & the codeword decodes & both codewords decode \\
Attack & Next-frame prediction attack configuration & authors' reference
code; translation warp of 40 pixels on the 512-pixel grid; invert /
generate 10 / 10; empty prompt & authors' reference code; translation
warp of 40 pixels on the 512-pixel grid; invert / generate 10 / 10;
empty prompt \\
\hline
\end{tabular}
\end{table*}

\bibliographystyle{IEEEtran}
\bibliography{references}

@inproceedings{wen2023treering,
  author    = {Wen, Yuxin and Kirchenbauer, John and Geiping, Jonas and Goldstein, Tom},
  title     = {Tree-Rings Watermarks: Invisible Fingerprints for Diffusion Images},
  booktitle = {Advances in Neural Information Processing Systems (NeurIPS)},
  volume    = {36},
  year      = {2023}
}

@inproceedings{qiu2025nfpa,
  author    = {Qiu, Huming and Wang, Zhaoxiang and Zhang, Mi and Zhang, Xiaohan and You, Xiaoyu and Yang, Min},
  title     = {The Future Unmarked: Watermark Removal in {AI}-Generated Images via Next-Frame Prediction},
  booktitle = {Advances in Neural Information Processing Systems (NeurIPS)},
  volume    = {38},
  year      = {2025}
}

@inproceedings{zhang2024zodiac,
  author    = {Zhang, Lijun and Liu, Xiao and Viros Martin, Antoni and Xiong Bearfield, Cindy and Brun, Yuriy and Guan, Hui},
  title     = {Attack-Resilient Image Watermarking Using Stable Diffusion},
  booktitle = {Advances in Neural Information Processing Systems (NeurIPS)},
  volume    = {37},
  year      = {2024}
}

@inproceedings{lu2025vine,
  author    = {Lu, Shilin and Zhou, Zihan and Lu, Jiayou and Zhu, Yuanzhi and Kong, Adams Wai-Kin},
  title     = {Robust Watermarking Using Generative Priors Against Image Editing: From Benchmarking to Advances},
  booktitle = {International Conference on Learning Representations (ICLR)},
  year      = {2025}
}

@inproceedings{yang2024gaussianshading,
  author    = {Yang, Zijin and Zeng, Kai and Chen, Kejiang and Fang, Han and Zhang, Weiming and Yu, Nenghai},
  title     = {Gaussian Shading: Provable Performance-Lossless Image Watermarking for Diffusion Models},
  booktitle = {IEEE/CVF Conference on Computer Vision and Pattern Recognition (CVPR)},
  pages     = {12162--12171},
  year      = {2024}
}

@inproceedings{ci2024ringid,
  author    = {Ci, Hai and Yang, Pei and Song, Yiren and Shou, Mike Zheng},
  title     = {{RingID}: Rethinking Tree-Ring Watermarking for Enhanced Multi-Key Identification},
  booktitle = {European Conference on Computer Vision (ECCV)},
  pages     = {338--354},
  year      = {2024}
}

@inproceedings{fernandez2023stablesignature,
  author    = {Fernandez, Pierre and Couairon, Guillaume and J{\'e}gou, Herv{\'e} and Douze, Matthijs and Furon, Teddy},
  title     = {The Stable Signature: Rooting Watermarks in Latent Diffusion Models},
  booktitle = {IEEE/CVF International Conference on Computer Vision (ICCV)},
  pages     = {22466--22477},
  year      = {2023}
}

@inproceedings{zhu2018hidden,
  author    = {Zhu, Jiren and Kaplan, Russell and Johnson, Justin and Fei-Fei, Li},
  title     = {{HiDDeN}: Hiding Data With Deep Networks},
  booktitle = {European Conference on Computer Vision (ECCV)},
  pages     = {682--697},
  year      = {2018},
  doi       = {10.1007/978-3-030-01267-0_40}
}

@inproceedings{bui2023rosteals,
  author    = {Bui, Tu and Agarwal, Shruti and Yu, Ning and Collomosse, John},
  title     = {{RoSteALS}: Robust Steganography Using Autoencoder Latent Space},
  booktitle = {IEEE/CVF Conference on Computer Vision and Pattern Recognition Workshops (CVPRW)},
  pages     = {933--942},
  year      = {2023}
}

@inproceedings{huang2025ensemble,
  author    = {Huang, Tzuhsuan and Yeo, Cheng Yu and Huang, Tsai-Ling and Shuai, Hong-Han and Cheng, Wen-Huang and Chen, Jun-Cheng},
  title     = {Enhancing Robustness in Post-Processing Watermarking: An Ensemble Attack Network Using {CNNs} and Transformers},
  booktitle = {Proceedings of the 18th ACM Workshop on Artificial Intelligence and Security (AISec)},
  pages     = {276--286},
  year      = {2025},
  doi       = {10.1145/3733799.3762985}
}

@inproceedings{guo2024freqmark,
  author    = {Guo, YiYang and Li, Ruizhe and Hui, Mude and Guo, Hanzhong and Zhang, Chen and Cai, Chuangjian and Wan, Le and Wang, Shangfei},
  title     = {{FreqMark}: Invisible Image Watermarking via Frequency Based Optimization in Latent Space},
  booktitle = {Advances in Neural Information Processing Systems (NeurIPS)},
  volume    = {37},
  year      = {2024}
}

@inproceedings{lee2026phasemark,
  author    = {Lee, Sung Ju and Cho, Nam Ik},
  title     = {{PhaseMark}: A Post-hoc, Optimization-Free Watermarking of {AI}-Generated Images in the Latent Frequency Domain},
  booktitle = {IEEE International Conference on Acoustics, Speech and Signal Processing (ICASSP)},
  year      = {2026}
}

@inproceedings{zhao2024provably,
  author    = {Zhao, Xuandong and Zhang, Kexun and Su, Zihao and Vasan, Saastha and Grishchenko, Ilya and Kruegel, Christopher and Vigna, Giovanni and Wang, Yu-Xiang and Li, Lei},
  title     = {Invisible Image Watermarks Are Provably Removable Using Generative {AI}},
  booktitle = {Advances in Neural Information Processing Systems (NeurIPS)},
  volume    = {37},
  year      = {2024}
}

@inproceedings{liu2025ctrlregen,
  author    = {Liu, Yepeng and Song, Yiren and Ci, Hai and Zhang, Yu and Wang, Haofan and Shou, Mike Zheng and Bu, Yuheng},
  title     = {Image Watermarks are Removable Using Controllable Regeneration from Clean Noise},
  booktitle = {International Conference on Learning Representations (ICLR)},
  year      = {2025}
}

@inproceedings{rombach2022ldm,
  author    = {Rombach, Robin and Blattmann, Andreas and Lorenz, Dominik and Esser, Patrick and Ommer, Bj{\"o}rn},
  title     = {High-Resolution Image Synthesis with Latent Diffusion Models},
  booktitle = {IEEE/CVF Conference on Computer Vision and Pattern Recognition (CVPR)},
  pages     = {10684--10695},
  year      = {2022}
}

@inproceedings{song2021ddim,
  author    = {Song, Jiaming and Meng, Chenlin and Ermon, Stefano},
  title     = {Denoising Diffusion Implicit Models},
  booktitle = {International Conference on Learning Representations (ICLR)},
  year      = {2021}
}

@inproceedings{balle2018hyperprior,
  author    = {Ball{\'e}, Johannes and Minnen, David and Singh, Saurabh and Hwang, Sung Jin and Johnston, Nick},
  title     = {Variational Image Compression with a Scale Hyperprior},
  booktitle = {International Conference on Learning Representations (ICLR)},
  year      = {2018}
}

@inproceedings{cheng2020learned,
  author    = {Cheng, Zhengxue and Sun, Heming and Takeuchi, Masaru and Katto, Jiro},
  title     = {Learned Image Compression with Discretized Gaussian Mixture Likelihoods and Attention Modules},
  booktitle = {IEEE/CVF Conference on Computer Vision and Pattern Recognition (CVPR)},
  pages     = {7939--7948},
  year      = {2020}
}

@inproceedings{meng2022sdedit,
  author    = {Meng, Chenlin and He, Yutong and Song, Yang and Song, Jiaming and Wu, Jiajun and Zhu, Jun-Yan and Ermon, Stefano},
  title     = {{SDEdit}: Guided Image Synthesis and Editing with Stochastic Differential Equations},
  booktitle = {International Conference on Learning Representations (ICLR)},
  year      = {2022}
}

@inproceedings{lin2014coco,
  author    = {Lin, Tsung-Yi and Maire, Michael and Belongie, Serge and Hays, James and Perona, Pietro and Ramanan, Deva and Doll{\'a}r, Piotr and Zitnick, C. Lawrence},
  title     = {Microsoft {COCO}: Common Objects in Context},
  booktitle = {European Conference on Computer Vision (ECCV)},
  pages     = {740--755},
  year      = {2014}
}

@inproceedings{karras2019stylegan,
  author    = {Karras, Tero and Laine, Samuli and Aila, Timo},
  title     = {A Style-Based Generator Architecture for Generative Adversarial Networks},
  booktitle = {IEEE/CVF Conference on Computer Vision and Pattern Recognition (CVPR)},
  pages     = {4401--4410},
  year      = {2019}
}

@inproceedings{podell2024sdxl,
  author    = {Podell, Dustin and English, Zion and Lacey, Kyle and Blattmann, Andreas and Dockhorn, Tim and M{\"u}ller, Jonas and Penna, Joe and Rombach, Robin},
  title     = {{SDXL}: Improving Latent Diffusion Models for High-Resolution Image Synthesis},
  booktitle = {International Conference on Learning Representations (ICLR)},
  year      = {2024}
}

@misc{bfl2024flux,
  author       = {{Black Forest Labs}},
  title        = {{FLUX.1}},
  year         = {2024},
  howpublished = {\url{https://github.com/black-forest-labs/flux}}
}

@inproceedings{chen2024pixart,
  author    = {Chen, Junsong and others},
  title     = {{PixArt}-$\Sigma$: Weak-to-Strong Training of Diffusion Transformer for {4K} Text-to-Image Generation},
  booktitle = {European Conference on Computer Vision (ECCV)},
  year      = {2024}
}

@article{solachidis2001circular,
  author  = {Solachidis, Vassilios and Pitas, Ioannis},
  title   = {Circularly Symmetric Watermark Embedding in 2-{D} {DFT} Domain},
  journal = {IEEE Transactions on Image Processing},
  volume  = {10},
  number  = {11},
  pages   = {1741--1753},
  year    = {2001}
}

@misc{nguyenle2026transferable,
  author = {Nguyen-Le, Hong-Hanh and Tran, Van-Tinh and Nguyen, Tuan Dung and Le-Khac, Nhien-An},
  title  = {Transferable Multi-Bit Watermarking Across Frozen Diffusion Models via Latent Consistency Bridges},
  year   = {2026},
  note   = {arXiv:2603.20304}
}

@article{sun2026diffmark,
  author  = {Sun, Chen and Sun, Haiyang and Guo, Zhiqing and Diao, Yunfeng and Wang, Liejun and Ma, Dan and Yang, Gaobo and Li, Keqin},
  title   = {{DiffMark}: Diffusion-Based Robust Watermark Against Deepfakes},
  journal = {Information Fusion},
  volume  = {127},
  pages   = {103801},
  year    = {2026},
  doi     = {10.1016/j.inffus.2025.103801}
}

@inproceedings{an2026recovermark,
  author    = {An, Haonan and Ye, Xiaohui and Hua, Guang and Tao, Yihang and Cao, Hangcheng and Yu, Xiangyu and Fang, Yuguang},
  title     = {{RecoverMark}: Robust Watermarking for Localization and Recovery of Manipulated Faces},
  booktitle = {IEEE/CVF Conference on Computer Vision and Pattern Recognition (CVPR)},
  year      = {2026}
}

@misc{gowal2025synthid,
  author = {Gowal, Sven and others},
  title  = {{SynthID}-Image: Image Watermarking at Internet Scale},
  year   = {2025},
  note   = {arXiv:2510.09263}
}

@inproceedings{arabi2025hidden,
  author    = {Arabi, Kasra and Feuer, Benjamin and Witter, R. Teal and Hegde, Chinmay and Cohen, Niv},
  title     = {Hidden in the Noise: Two-Stage Robust Watermarking for Images},
  booktitle = {International Conference on Learning Representations (ICLR)},
  year      = {2025}
}

@inproceedings{li2025gaussmarker,
  author    = {Li, Kecen and Huang, Zhicong and Hou, Xinwen and Hong, Cheng},
  title     = {{GaussMarker}: Robust Dual-Domain Watermark for Diffusion Models},
  booktitle = {International Conference on Machine Learning (ICML)},
  volume    = {267},
  pages     = {34688--34701},
  year      = {2025}
}

@inproceedings{gesny2026guidance,
  author    = {Gesny, Emile and Giboulot, Eva and Furon, Teddy and Chappelier, Vivien},
  title     = {Guidance Watermarking for Diffusion Models},
  booktitle = {International Conference on Learning Representations (ICLR)},
  year      = {2026}
}

@inproceedings{sander2025wam,
  author    = {Sander, Tom and Fernandez, Pierre and Durmus, Alain and Furon, Teddy and Douze, Matthijs},
  title     = {Watermark Anything with Localized Messages},
  booktitle = {International Conference on Learning Representations (ICLR)},
  pages     = {45800--45830},
  year      = {2025}
}

@inproceedings{kassis2025unmarker,
  author    = {Kassis, Andre and Hengartner, Urs},
  title     = {{UnMarker}: A Universal Attack on Defensive Image Watermarking},
  booktitle = {IEEE Symposium on Security and Privacy (SP)},
  pages     = {2602--2620},
  year      = {2025},
  doi       = {10.1109/SP61157.2025.00005}
}

@inproceedings{lin2025crack,
  author    = {Lin, Junhua and Juarez, Marc},
  title     = {A Crack in the Bark: Leveraging Public Knowledge to Remove Tree-Ring Watermarks},
  booktitle = {34th USENIX Security Symposium},
  pages     = {7331--7348},
  year      = {2025}
}

@misc{shamshad2025firstplace,
  author = {Shamshad, Fahad and Bakr, Tameem and Shaaban, Yahia Salaheldin and Hussein, Noor Hazim and Nandakumar, Karthik and Lukas, Nils},
  title  = {First-Place Solution to the {NeurIPS} 2024 Invisible Watermark Removal Challenge},
  year   = {2025},
  note   = {arXiv:2508.21072}
}

@inproceedings{francati2026codinglimits,
  author    = {Francati, Danilo and Goonatilake, Yasas Nuwan and Pawar, Shashank and Venturi, Daniele and Ateniese, Giuseppe},
  title     = {The Coding Limits of Robust Watermarking for Generative Models},
  booktitle = {IEEE European Symposium on Security and Privacy (EuroS\&P)},
  year      = {2026}

}

@inproceedings{fang2025syntag,
  author    = {Fang, Han and Chen, Kejiang and Ma, Zehua and Deng, Jiajun and Li, Yicong and Zhang, Weiming and Chang, Ee-Chien},
  title     = {{SynTag}: Enhancing the Geometric Robustness of Inversion-Based Generative Image Watermarking},
  booktitle = {IEEE/CVF International Conference on Computer Vision (ICCV)},
  pages     = {15416--15425},
  year      = {2025}
}

@inproceedings{fang2025cosda,
  author    = {Fang, Han and Chen, Kejiang and Yang, Zhihua and Cui, Bolin and Zhang, Weiming and Chang, Ee-Chien},
  title     = {{CoSDA}: Enhancing the Robustness of Inversion-Based Generative Image Watermarking Framework},
  booktitle = {AAAI Conference on Artificial Intelligence},
  volume    = {39},
  pages     = {2888--2896},
  year      = {2025}
}

@inproceedings{wang2025roar,
  author    = {Wang, Hanyi and Fang, Han and Wang, Shi-Lin and Chang, Ee-Chien},
  title     = {{ROAR}: Reducing Inversion Error in Generative Image Watermarking},
  booktitle = {IEEE/CVF International Conference on Computer Vision (ICCV)},
  pages     = {19742--19751},
  year      = {2025}
}

@article{cox1997spread,
  author  = {Cox, Ingemar J. and Kilian, Joe and Leighton, F. Thomson and Shamoon, Talal},
  title   = {Secure Spread Spectrum Watermarking for Multimedia},
  journal = {IEEE Transactions on Image Processing},
  volume  = {6},
  number  = {12},
  pages   = {1673--1687},
  year    = {1997}
}

@inproceedings{kutter2000copy,
  author    = {Kutter, Martin and Voloshynovskiy, Sviatoslav and Herrigel, Alexander},
  title     = {Watermark copy attack},
  booktitle = {Proc. SPIE 3971, Security and Watermarking of Multimedia Contents II},
  year      = {2000},
  doi       = {10.1117/12.384991}
}

@book{cox2008watermarking,
  author    = {Cox, Ingemar J. and Miller, Matthew L. and Bloom, Jeffrey A. and Fridrich, Jessica and Kalker, Ton},
  title     = {Digital Watermarking and Steganography},
  edition   = {2nd},
  publisher = {Morgan Kaufmann},
  year      = {2008}
}

@inproceedings{zhang2018lpips,
  author    = {Zhang, Richard and Isola, Phillip and Efros, Alexei A. and Shechtman, Eli and Wang, Oliver},
  title     = {The Unreasonable Effectiveness of Deep Features as a Perceptual Metric},
  booktitle = {Proc. IEEE/CVF Conf. Computer Vision and Pattern Recognition (CVPR)},
  year      = {2018}
}
\end{document}